\pdfoutput=1
\documentclass[letterpaper,twocolumn,10pt]{article}
\PassOptionsToPackage{dvipsnames}{xcolor} %
\usepackage{usenix2019_v3}

\usepackage{amssymb}
\usepackage{booktabs} %
\usepackage{cite}     %

\usepackage[utf8]{inputenc}
\usepackage[russian, english]{babel}

\usepackage{amsmath,amsfonts,amsthm} %
\usepackage{comment}                         %
\usepackage{ifthen}                          %
\usepackage{minibox}                         %
\usepackage{multirow}                        %
\usepackage{suffix}                          %
\usepackage{graphicx}                        %
\usepackage{svg}
\usepackage{tikz}                            %
\usetikzlibrary{arrows.meta, positioning, fit, backgrounds, calc}
\usepackage{xurl}
\usepackage{xargs}                           %
\usepackage{xcolor}                          %
\usepackage{hyperref} %
\usepackage[capitalise]{cleveref}            %
\usepackage{hyphenat}                        %
\usepackage{subcaption}                      %
\usepackage{fancyvrb}                        %
\usepackage{supertabular}                    %
\usepackage{xspace}                          %
\usepackage{microtype}                       %
\usepackage{siunitx}
\usepackage{colortbl}
\usepackage{makecell}
\usepackage[dvipsnames]{xcolor}

\usepackage{gnuplot-lua-tikz}                %

\usepackage[inline]{enumitem}

\hypersetup{breaklinks=true}

\newcommand\ie{i.e.,\xspace}
\newcommand\eg{e.g.,\xspace}

\newcommand{\ignore}[1]{}

\iftrue
  \newcommand{\newcommenter}[3]{%
    \newcommand{#1}[1]{%
      {\color{#2}%
          \fbox{\bfseries\sffamily\scriptsize{#3}}%
          {\small$\blacktriangleright$\textsf{\emph{##1}}$\blacktriangleleft$}%
        }~%
    }%
  }
\else
  \newcommand{\newcommenter}[3]{\newcommand{#1}[1]{}}
\fi

\newcommenter{\sk}{teal}{Shun}

\newcommand{\para}[1]{\vspace{1pt}\noindent\textbf{{#1.}\xspace}}

\def\dash---{\kern.16667em---\penalty\exhyphenpenalty\hskip.16667em\relax}

\newenvironment{CompactItemize}%
{\begin{list}{$\blacktriangleright$}%
    {\leftmargin=\parindent \itemsep=2pt \topsep=2pt
      \parsep=0pt \partopsep=0pt}}%
    {\end{list}}

\newcolumntype{j}[1]{>{\centering\arraybackslash\hspace{0pt}}p{#1}}
\newcolumntype{k}[1]{>{\arraybackslash\hspace{0pt}}p{#1}}
\newcolumntype{C}[1]{>{\centering\arraybackslash}m{#1}}

\newtheorem{theorem}{Theorem}
\newtheorem{definition}{Definition}
\newtheorem{corollary}{Corollary}
\newtheorem{lemma}{Lemma}

\usepackage{fvextra}
\input{minted-frozen/style.tex}
\begingroup\catcode`\'=\active\gdef\PYGZsq{'}\endgroup
\def\PYGZhy{\mbox{-}}
\DefineVerbatimEnvironment{MintedVerbatim}{Verbatim}{}
\newcommand{\mintedfrozenblock}[2]{\begingroup\fvset{#1}#2\endgroup}
\newcommand{\mintedfrozeninline}[2]{\begingroup#1\ttfamily#2\unskip\endgroup}

\newcommand{\sysname}{Unute}
\newcommand{\sys}{\sysname\xspace}
\newcommand{\sysG}{\sysname$_G$\xspace}
\newcommand{\sysC}{\sysname$_C$\xspace}
\newcommand{\wasmc}{wasm2c\xspace}
\newcommand{\specloc}{$\sim$2.4\,KLOC\xspace}
\newcommand{\mvpspecloc}{$\sim$1.8\,KLOC\xspace}
\newcommand{\printerloc}{$\sim$600\,LOC\xspace}
\newcommand{\driverloc}{$\sim$100\,LOC\xspace}
\newcommand{\runtimeloc}{$\sim$300\,LOC\xspace}
\newcommand{\tcbloc}{$\sim$3.4\,KLOC\xspace} %
\newcommand{\compilerloc}{$\sim$5.1\,KLOC\xspace}
\newcommand{\mvpcompilerloc}{$\sim$4\,KLOC\xspace}
\newcommand{\proofloc}{$\sim$50\,KLOC\xspace}
\newcommand{\yolo}{W2F\xspace}

\usepackage{MnSymbol}

\begin{document}

\date{}

\title{A fast, formally verified, and trustworthy Wasm compiler}

\author{
{\rm Shun Kashiwa}\quad
{\rm Sierra Rowley}\quad
{\rm Daniel Bonkowsky}\quad
{\rm Vivien Rindisbacher}\\
{\rm Shravan Narayan$^\star$}
\quad
{\rm Deian Stefan}\\
\quad\\
UC San Diego\quad
$^\star$UT Austin
} %

\maketitle

\begin{abstract}
We describe \sys, the first formally verified WebAssembly
(Wasm) compiler.
Wasm is widely used as an intermediate language for isolation:
systems ranging from Firefox to Akamai's serverless platform
simply compile untrusted code to Wasm (before compiling to native code)
to get isolation ``for free''.
Alas, the recent flurry of AI-driven vulnerability reports
has not spared the Wasm ecosystem: toolchains like Wasmtime
release security patches almost weekly.
Rather than chasing bugs, we address correctness at the source:
we implement \sys in Rocq and, like recent verification efforts,
use AI agents to develop its proof.
Unlike these efforts, however, we write the specifications ourselves.
Our initial attempt took a wholly agent-driven approach and
produced a compiler with a mechanically checked 100KLOC proof
that passed all Wasm specification tests, but whose seemingly
reasonable specifications were subtly wrong.
Instead, we build on trustworthy semantics from WasmCert-Coq and CompCert,
write our own $\sim$2.4\,KLOC specification,
and implement the compiler in $\sim$4\,KLOC.
This simplifies the proof (we generate a $\sim$50\,KLOC proof in roughly 20
hours) and lets agents optimize the compiler without compromising correctness.
\sys implements Wasm 1.0 to spec and is fast: on SPEC 2006,
it matches production wasm2c (compiled with Clang) and is more than
twice as fast as vWasm, even with CompCert as its backend, while
providing much stronger guarantees.

\end{abstract}

\section{Introduction}

WebAssembly~\cite{wasm} (Wasm) is a portable intermediate representation (IR) that
allows developers to produce binaries with deterministic semantics, strict
isolation guarantees, and minimal overhead over native code for any platform.
This design has made Wasm incredibly successful in the browser %
and beyond---e.g.,
Wasm is used by Firefox and VSCode to sandbox untrusted third-party libraries and
extensions, respectively~\cite{rlbox,vscodewasm};
by serverless and edge platforms to isolate tenant
functions~\cite{fastly-wasm, cloudflare-wasm, akamai-wasm};
and by many blockchains as their smart contract layer~\cite{stellar, ripple, cosmos, polkadot}.

The key to Wasm's success in providing portable and safe semantics is that it
was designed alongside a formal specification from the start~\cite{wasm},
which has since been mechanized in Isabelle~\cite{watt2018mechanising} and
Rocq~\cite{watt2021wasmcert}, each with a verified interpreter.
However, real users of Wasm don't use these reference interpreters, and instead opt
for high-performance Wasm IR interpreters or JIT/AOT
compilers~\cite{wasm2c, wamr, wasmtime, fastly-wasm, v8-wasm-pipeline, spidermonkey-wasm, jsc-wasm},
the majority of which offer no formal guarantees.
Existing attempts to verify Wasm backend properties only verify a subset of
Wasm properties or small parts of these compiler toolchains---that
isolation holds~\cite{veriwasm, rwasm}, or that instruction
selection is correct~\cite{crocus}.
Meanwhile, production Wasm compilers and runtimes continue to exhibit bugs,
increasingly exposed by agentic bug-finding tools.
Thus, despite almost a decade of investment in Wasm's design and tool
development, developers still face the same fundamental tradeoff as
with native code: use a formally verified reference implementation that is
too slow for many production workloads, or use a fast compiler without
end-to-end correctness guarantees.

Closing this gap requires a compiler that is both mechanically verified and
fast enough for production use.
Achieving this combination has traditionally required enormous effort:
for example, it took CompCert nearly a decade to be released for commercial use.
Recent advances in AI-assisted theorem proving~\cite{autoverus,baldur,rango,anthropic2026formal}
offer a way to reduce this burden, but also raise questions about trustworthiness:
using agents to develop both the compiler and its specifications
risks producing proofs of incorrect properties.

Our own experience illustrates this problem.
In an initial attempt,
we used agents to develop an end-to-end verified Wasm compiler,
including its specifications and proof.
The resulting compiler passed the generated test suite and came with a
mechanically checked proof spanning $\sim$100\,KLOC.
Yet, the specifications were subtly incorrect, invalidating the guarantees
established by the proof.
This experience taught us an important lesson:
we must think carefully about which parts of the verification process
to delegate to agents.

Formal verification offers powerful guarantees, but \emph{shifts}
trust from code to specification.
Confirming that a specification is correct requires understanding the
semantics it is stated over and the assumptions it makes.
Natural language descriptions provided by agents are not enough:
the subtle details that determine (or undermine) correctness are encoded in the
definitions and semantics of the mechanization itself, and can be glossed
over or omitted when explained.
In practice, this can in turn mean giving up on the trustworthiness of the
mechanization effort altogether.

In this paper we describe our experience using agents to build the first fully
verified and \emph{trustworthy} AOT Wasm compiler.
\sys is implemented in \mvpcompilerloc of Rocq, with a specification
of \specloc, and compiles Wasm to C by
reusing the mature mechanizations of WasmCert~\cite{watt2021wasmcert} and
CompCert~\cite{leroy2009backend}.
Our approach is guided by three observations.
First, mature, heavily scrutinized mechanizations of Wasm and C provide
a foundation to write the compiler and its top-level specifications and
theorems ourselves.
Second, targeting C avoids the substantial proof burden of
an architecture-specific backend, while allowing \sys to serve as an
almost drop-in replacement for wasm2c, which is used in Firefox for its
performance and cross-platform support~\cite{wasm2c}.
Third, recent advances in AI-assisted theorem proving
reduce the effort of constructing large, mechanically checked proofs.
Together, these observations allow us to build a fully verified compiler
that is both practical and performant.

We evaluate \sys against production Wasm compilers, including
Wasmtime~\cite{wasmtime} (used by many companies in the Bytecode Alliance) and
wasm2c~\cite{wasm2c} (used by Firefox to isolate libraries), as well as
verified compilers like vWasm~\cite{rwasm}.
We evaluate \sys on the PolyBench-C and SPEC CPU2006 benchmark suites, and on a
real-world workload sandboxing the Graphite font-shaping library in Firefox.
Our results show that \sys achieves performance comparable to production
compilers---matching wasm2c on SPEC CPU2006 when using Clang as its C
backend---and is more than twice as fast as vWasm, while providing
substantially stronger correctness guarantees.

\para{Organization}
The rest of this paper is organized as follows.
We first describe how Wasm compilers fail and where existing verification
efforts fall short, lay out the design goals of a fully verified compiler, and
show how our first, fully agentic attempt at building one went wrong
(\S\ref{sec:background}).
We then give an overview of \sys and the C code it generates
(\S\ref{sec:compiler}), and present the theorems we prove about this
code---semantic correctness and isolation (\S\ref{sec:theorem}).
Next, we describe how we gained confidence in \sys beyond its proofs, i.e., why
\sys's approach is trustworthy: writing the compiler and theorems by hand and
using agents only for proofs, checking our theorems for vacuity, and building a
harness for finding bugs in Wasm runtimes (\S\ref{sec:discussion}).
We evaluate \sys's performance, development effort, TCB, and ability
to rule out bugs found in other Wasm compilers (\S\ref{sec:eval}).
Finally, we contextualize our effort within the large body of excellent,
existing work (\S\ref{sec:related-work}).

\section{A brief on verified Wasm compilation}
\label{sec:background}

We first give a refresher on WebAssembly (Wasm) as used
outside the browser, how Wasm compilers fail in the wild, and where existing
verification efforts fell short.
We then outline the design goals of a fully verified compiler intended to
bridge this gap and describe what it takes to build such a compiler with AI
agents---and how a fully agentic effort can go wrong.

\subsection{Compile to Wasm, get sandboxing for free}

Outside the browser, Wasm is used as an intermediate representation (IR) for
sandboxing.
As mentioned, Akamai and Fastly sandbox tenant code running on their edge
platforms, Microsoft and Cosmonic sandbox AI agents, Mozilla sandboxes
third-party C libraries, and Stellar and Ripple sandbox smart contracts---all
using Wasm.
Mechanically, they do this by simply compiling the untrusted code to a Wasm
\emph{module} before compiling it to machine code.

Wasm modules are, by design, isolated:
at the language level each Wasm module encapsulates a set of functions, a
linear memory, data segments used to initialize the linear memory, and a set of
(function pointer) tables and globals.
Wasm ensures that module functions can only access the memory of and call
functions that belong to (or are imported by) the module.
The \texttt{get} function defined in Figure~\ref{fig:wasm-example}, for example,
calls a function imported from the host, \texttt{env.log}, and accesses the
module's linear memory (declared with \texttt{memory}) at offset \texttt{\$a};
there is no way for the function to access memory or execute code outside this
boundary.
Wasm even has a formal semantics that guarantees this isolation
property, simply as a corollary of its \emph{type safety}, which says that
``valid, well-typed Wasm code doesn't go wrong~\cite{pierce2002type, wasm}''.

\begin{figure}[t]
  \mintedfrozenblock{xleftmargin=0pt, fontsize=\footnotesize}{\input{minted-frozen/watfile-1.tex}}
  \caption{A small Wasm module, in Wasm's text format.}
  \label{fig:wasm-example}
\end{figure}

\subsection{How Wasm compilers fail}
In practice, however, things \emph{do} go wrong.
Wasm's promise is to run on any platform at near-native speeds so, unlike prior
software sandboxing efforts~\cite{tan-sfi-survey, wahbe1993efficient, nacl,
nacl64, lfi}, Wasm compilers try to optimize even security-critical code.
This means production Wasm compilers are huge, complex systems.
And, like other huge and complex compilers that produce efficient code (e.g.,
Clang), these compilers are buggy.
In our effort to harden \sys, for example, we built a bugfinding harness
(\Cref{sec:discussion:harness}) that found bugs in almost every Wasm
compiler---from Wasmtime, to \wasmc, WAMR, and Wasmi.

\para{Sandbox breaks}
Bugs in compilers can often break Wasm's isolation guarantees.
Consider, for example, the following Wasm module which we used to break out of
Wasmtime's sandbox on aarch64~\cite{anon-bug-wasmtime-12}:
\mintedfrozenblock{xleftmargin=\parindent, breaklines=true, fontsize=\footnotesize}{\begin{MintedVerbatim}[commandchars=\\\{\}]
\PYG{p}{(}\PYG{k}{module}
  \PYG{p}{(}\PYG{k}{memory} \PYG{l+m+mi}{1}\PYG{p}{)}
  \PYG{p}{(}\PYG{k}{data} \PYG{p}{(}\PYG{n+nb}{i32.const} \PYG{l+m+mi}{0}\PYG{p}{)} \PYG{l+s+s2}{\PYGZdq{}}\PYG{l+s+se}{\PYGZbs{}ff}\PYG{l+s+s2}{\PYGZdq{}}\PYG{p}{)}
  \PYG{p}{(}\PYG{k}{data} \PYG{p}{(}\PYG{n+nb}{i32.const} \PYG{l+m+mi}{99}\PYG{p}{)} \PYG{l+s+s2}{\PYGZdq{}}\PYG{l+s+se}{\PYGZbs{}de}\PYG{l+s+se}{\PYGZbs{}ad}\PYG{l+s+se}{\PYGZbs{}be}\PYG{l+s+se}{\PYGZbs{}ef}\PYG{l+s+s2}{\PYGZdq{}}\PYG{p}{)}
  \PYG{p}{(}\PYG{k}{func} \PYG{p}{(}\PYG{k}{export} \PYG{l+s+s2}{\PYGZdq{}}\PYG{l+s+s2}{exploit}\PYG{l+s+s2}{\PYGZdq{}}\PYG{p}{)} \PYG{p}{(}\PYG{k}{result} \PYG{k+kt}{i32}\PYG{p}{)}
    \PYG{n+nb}{i32.const} \PYG{l+m+mi}{0}
    \PYG{n+nb}{i32.load8\PYGZus{}s}          \PYG{c+c1}{;; 0xFFFFFFFF (\PYGZhy{}1)}
    \PYG{n+nb}{i32.load} \PYG{k}{offset}\PYG{o}{=}\PYG{l+m+mi}{100}\PYG{p}{)}\PYG{p}{)}
\end{MintedVerbatim}
}
This module has a linear memory, two data segments, and one
exported function \texttt{exploit}.
Wasmtime \emph{instantiates} this module by allocating a 64\,KiB (one-page)
linear memory and initializes it with the two data segments: the byte
\texttt{0xFF} at address 0, and the four bytes \texttt{DEADBEEF} at 99--102.

Once the module is instantiated, the host (embedding the Wasm module) can then
call \texttt{exploit}.
Wasm is a stack machine so, when \texttt{exploit} is called,
\texttt{i32.const 0} first pushes the 32-bit value zero onto the stack.
Next, \texttt{i32.load8\_s} pops this value as an address, reads the byte at
that address (\texttt{0xFF}), sign-extends it to 32 bits,
and pushes the result (\texttt{0xFFFFFFFF}) onto the stack.
Finally, \texttt{i32.load offset=100} pops this value and uses it as the
address for a 4-byte load with a static offset of 100.
Because Wasm always interprets the address operand of a load as an unsigned
integer, \texttt{i32.load offset=100} accesses address \texttt{0xFFFFFFFF}
$+\,100 = 4294967395$, which is far beyond the end of the 64\,KiB memory.
This is normally fine: the function should trap (as the Wasm semantics says).

But, Wasmtime's backend (Winch) was buggy:
on aarch64, Winch compiled \texttt{i32.load8\_s} into an instruction that
sign-extends the loaded byte to the \emph{full} 64-bit register, leaving the
register holding \texttt{0xFFFFFFFF\_FFFFFFFF}.
When computing the address for the second load, Winch then added this 64-bit
register to the base address of the linear memory (without clearing its upper
32 bits), so the address became \texttt{base + 0xFFFFFFFF\_FFFFFFFF + 100};
this wraps around to \texttt{base + 99}.
As a result, executing \texttt{exploit} returns \texttt{0xEFBEADDE} (the bytes
\texttt{DEADBEEF} read as little-endian) instead of trapping.
An attacker, however, could instead turn the computed address to point outside
the sandbox (e.g., to read secrets that belong to the runtime or another
tenant's module).

\para{Miscompilations}
Even if we can catch such sandboxing bugs (e.g., by using a tool like
VeriWasm~\cite{veriwasm} to verify the presence of sandboxing checks at the
binary level, or using a verified compiler like vWasm~\cite{rwasm} to insert
sandboxing checks at the very end), Wasm compilers can still miscompile code.
For example, Wasmtime had another bug in its x86\_64 backend, which lowered
$(x \ll a) \mid (y \gg b)$ to a single \texttt{shld} instruction whenever
$a + b$ equaled the bit width, overlooking that Wasm shift amounts are taken
modulo the bit width. A shift by 32 (i.e., by 0) thus yielded an incorrect
result~\cite{cranelift-shld-lowering}.
Wasmi incorrectly fused consecutive register copies into a single instruction
but reordered them in the process, so a register was overwritten before being
read~\cite{wasmi-copy-reorder}.
Almost every Wasm compiler had similar bugs---and, in many domains,
miscompilations become security vulnerabilities:
miscompiling Wasm smart contracts~\cite{stellar, ripple, cosmos, polkadot} or
database user-defined functions~\cite{wasm-in-singlestore}, for example, can
respectively let attackers steal funds and corrupt database query
results~\cite{anatomist2024swaylend,gelfand2026cosmosevm}.

\para{Gaps in verification}
In practice, even the verification tools designed to catch Wasm compilation
bugs are falling short.
VeriWasm~\cite{veriwasm}, for example, was used to verify the sandbox safety of
binaries produced by early versions of Wasmtime's Cranelift compiler.
Unfortunately, VeriWasm itself was not verified---only a model of it was
verified---and, in practice, this resulted in VeriWasm incorrectly modeling
assembly instructions and missing Cranelift miscompilations (that similarly
incorrectly modeled instruction semantics~\cite{alexcrichton2023ghsaff4p}).
More significantly, VeriWasm did not evolve with Cranelift~\cite{cfallin2023wasmtime6090}.
Today, Cranelift's Winch backend uses Arrival~\cite{arrival}
to verify instruction selection against an authoritative ISA semantics.
This exactly eliminates the class of model bugs VeriWasm had and kinds of bugs
we found in vWasm~\cite{vwasm-issue}.\footnote{
Like VeriWasm, vWasm's proofs rely on new ISA semantics for x86\_64, which had
similar modeling bugs: vWasm's formal model interprets
a bounds check against the memory size in exact arithmetic, even though the
x86\_64 \texttt{cmp} instruction expects a 32-bit immediate~\cite{vwasm-issue}.
For memories larger than 2~GiB, the compiler emits an immediate
that doesn't fit in 32 bits which (when truncated and sign-extended) means
accessing an incorrect address.
}
Alas, the lack of authoritative semantics for architectures like x86\_64 means
some backends remain unverified (and buggy~\cite{pchickey2026ghsawpp4}).
And likely because of this (and because aarch64 is less popular), Cranelift
didn't stay in sync with the verification effort either---and, thus,
miscompilation bugs like the one we describe above, which Arrival could have
caught, crept back in~\cite{anon-bug-wasmtime-12}.
Finally, even if we do---and we \emph{should}---verify every backend, bugs
abound in the rest of the compiler---from optimization passes to the code
generation printer~\cite{pchickey2026ghsawpp4, pchickey2026ghsa897f,
pchickey2026ghsamghf, pchickey2026ghsagrwg, anon-bug-wasmtime-09}.

\subsection{Design goals of a verified compiler}
\label{subsec:design-goals}
Existing efforts to verify Wasm compilation are clearly no longer scaling to
production compilers.
The now-weekly security advisories---thanks to agentic bugfinding---for
production compilers like Cranelift suggest we need to revisit compiler
verification.
Specifically, we need to build compilers that are:
\begin{enumerate}[itemsep=0pt,parsep=0pt,topsep=2pt,leftmargin=*]
\item \textbf{Functionally correct}: Wasm is used in many security-critical
	domains where correctness---and not just isolation---matters. This
	means we need to follow in the footsteps of
		Arrival~\cite{crocus, arrival}, and not vWasm~\cite{rwasm}.\footnote{
			To vWasm's credit, the authors only gave up on proving
			correctness and focused on security because the
			verification effort was too big a task to take on at
			the time.
		}
\item \textbf{Mechanically verified}: A verification effort that is partial or
	decoupled from the compiler implementation will inevitably have cracks
		(e.g., as we saw with Arrival and VeriWasm). We thus need to
		verify and mechanically check (using a theorem prover like
		Rocq) the compiler itself.
\item \textbf{Fast}: Since Wasm promises ``near-native'' speeds, any compiler
	not within the ballpark (and, e.g., Cranelift shipped with
		2--2.5$\times$ overheads~\cite{narayan2019bugzilla1584414}) has
		little chance of adoption.
\item \textbf{Trustworthy}: It's clear that agents can scale compiler verification,
	as we and others~\cite{rinard2026testing} show. But, for this effort to be
	\emph{trustworthy}, we need a small trusted computing base (TCB)
	and \emph{evidence} to trust it.
Our experience building \sys---especially our first attempt, which we
		describe next---and the twelve confirmed bugs our bugfinding
		harness found in the Axon compiler~\cite{rinard2026personal,
		rinard2026axon036e0f3}, show that it's all too easy for agents
		to introduce subtle bugs that question the trustworthiness of
		the whole effort.
\end{enumerate}
\para{\sys}
We built \sys, a Wasm-to-C compiler, in Rocq with these goals in mind.
We took this approach of compiling Wasm to C for three reasons.
First, this lets us reuse trustworthy foundations: Wasm and C have mechanized,
battle-tested semantics in Rocq---respectively WasmCert~\cite{watt2021wasmcert}
and CompCert~\cite{leroy2009backend}---which were developed and scrutinized
independently of any compiler between them (and thus bugs in the language
semantics will be independent of bugs in our compiler).
Second, and the reason we chose C instead of another target language (e.g.,
LLVM and Vellvm~\cite{vellvmssa,beck2025vellvm}), is because this lets us use \sys
as an almost drop-in replacement for \wasmc, which is used in Firefox because
of its speed and cross-platform support~\cite{rlbox}.\footnote{
	Agents make it possible to build an optimizing compiler that targets
	assembly directly (instead of via C). This can yield a fast
	compiler, but gives up existing independent mechanizations and,
	ultimately, trustworthiness. We, instead, think agents should be used
	to implement aggressive optimizations in compilers like CompCert---to
	bring its performance closer to that of Clang and GCC---and
	make these mechanizations even more powerful abstractions.
}
Finally, the semantic gap between Wasm and C is relatively small, so proving
the compiler correct should be easier than it would be if we targeted, say,
x86\_64; we don't
really care about making the proofs easier to write, but we \emph{do} care
about the proof statements---especially since large jumps in abstraction can
lead to subtle bugs.

\subsection{How agentic verification can fail}
\label{sec:yolocert}
Our first implementation of \sys was in the style of recent work on large,
agentic verification~\cite{rinard2026testing,kaashoek2026extending,safejit}:
we used Claude Code (with the frontier models at the time, Opus 4.5 and 4.6,
and Fable 5) to implement the compiler, specifications, proofs, and testing
infrastructure.
Specifically, we used the subagent-driven development methodology from
Superpowers~\cite{superpowers2025}, which organizes development as a sequence
of independently executed and reviewed tasks.
Each task was assigned to a fresh coding agent with an isolated context and
narrowly scoped requirements; other agents reviewed the resulting code, which
was refined until their issues were addressed.

We oversaw the design of the compiler's public interface and the top-level
theorem statements, iterating with the agent as it---really, its
subagents---implemented the compiler and wrote the proofs.
Like other agentic verification
efforts~\cite{rinard2026testing,kaashoek2026extending,safejit}, we did this by
interacting with the agents in \emph{English}---our ``level of discussion with
the agent was far above the specific syntax [of]
Rocq''~\cite{kaashoek2026extending}.
And, to our delight, the agent produced a compiler in a few iterations that
passed its test suite, compiled and ran PolyBench-C and SPEC CPU2006
benchmarks, and came with a proof that Rocq accepted without \texttt{Admitted}
or non-standard axioms.

Unfortunately, looking underneath the hood revealed that our verified compiler,
Wasm2False (\yolo), was bogus---and, fundamentally, that \emph{syntax matters}:
operating on English can reintroduce the same gaps (and bugs) of pen-and-paper
proofs that mechanization is meant to address.

\para{Bad premises}
We found the first bug once we started testing the compiler on Wasm's spec
tests.
The compiler, for some Wasm modules, %
generated module-initialization code that used an undefined global---and thus
didn't actually compile.
The proof didn't catch this because of a bug in the
specification of the module-instantiation theorem.
Specifically, a premise, vaguely named \texttt{seg\_init\_facts}, buried in the
instantiation theorem's \emph{80 hypotheses} was incorrect.
After expanding \emph{three layers} of nested definitions, we found that
\yolo defines \texttt{seg\_id} only if the Wasm instance has \emph{exactly one} data segment;
WasmCert, however, initializes the memory with the segment data if the module
has \emph{at least one} segment.
This means the premise is \emph{unsatisfiable} for some modules---and thus
the entire theorem is vacuously true.

\para{Vacuous theorems}
Auditing one of the top-level correctness statements revealed an even more
serious problem.
Like other certified compilers~\cite{leroy2009backend}, the top-level statement
we wanted Claude to prove is \emph{backward simulation}, which relates the
behaviors of the source and target programs---in particular, it says that
every behavior of the target C program is exhibited by the source Wasm
program.
This seemed straightforward---especially since CompCert provides abstractions
for stating and proving backward simulation (e.g., as CompCert does for its
many IR layers).
The theorem produced by the agents, however, had 65 premises---and one of these
stated \mintedfrozeninline{\small}{\PYG{o}{(}\PYG{k}{exists} \PYG{n}{s}\PYG{o}{,} \PYG{n}{initial\PYGZus{}state} \PYG{o}{(}\PYG{n}{Clight.semantics2} \PYG{n}{c}\PYG{o}{)} \PYG{n}{s}\PYG{o}{)}
}:
the compiled C program has a valid initial state under CompCert's Clight semantics.
CompCert, however, defines \texttt{initial\_state} only for \emph{whole} programs,
which start at \texttt{main} and take no arguments---yet
\yolo emits library functions (each taking a pointer to the module instance struct).
In other words, the premise was false for \emph{every} compiled module:
the seemingly reasonable theorem guaranteed nothing.
And, none of the reviewing agents flagged this.

\para{Testing is hard}
The above bugs were easy enough to fix. But their presence was a glaring
indication that our understanding at the level of discussion with the agent did
not translate to the Rocq code it produced.
We did not fully understand the compiler, its definitions, the theorems, or
their underlying assumptions.
We could try writing more tests to catch bugs, but this is hard.
We fixed all the bugs we found running multiple serious test suites (Wasm spec
tests, PolyBench, SPEC, and Claude's own suite);
more effective testing would require a deeper understanding of the
implementation, enough to identify the subtle cases and assumptions likely
to harbor bugs.

\para{Auditing is harder}
Auditing \yolo's theorem statements and their underlying definitions and
assumptions is even harder.
Claude's audit plan identified five top-level theorems, whose statements
collectively contained over \emph{250 premises}, with definitions nested
\emph{four to five} levels deep.
(Auditing the code it wrote without its help would've been a nightmare.)
Understanding these theorems required understanding not only the compiler,
but also the mechanized semantics and definitions from CompCert and WasmCert.
For example, recognizing the faulty \texttt{seg\_init\_facts} premise
required knowing how WasmCert represents data segments during instantiation
and how the compiler handles them.
Likewise, identifying the faulty \texttt{initial\_state} premise required
understanding CompCert's semantics and how they differed from the
execution model of a compiled Wasm module.
Finally, the bugs were extremely subtle: even unfolding the relevant
definitions was insufficient to identify them without careful scrutiny.

\para{Syntax matters}
We found that discussing the compiler's design in English with
the agent did not help us understand the compiler or its guarantees in enough
detail to trust the formalization any more than we would trust a pen-and-paper
proof.
Mechanization is valuable precisely because it forces us to specify details
explicitly, yet many of the explanations produced by the agent---both
during the implementation and audit---glossed over details that initially
seemed unimportant but were critical to the compiler's correctness.
The thing is, we don't actually need to understand every single detail (e.g.,
we don't really need to understand how \texttt{i32.add} is implemented, but we
\emph{do} need to understand how the compiler lays out the module data
structure in C since our theorem relates this state with that of Wasm).
So, we decided to start from scratch.
We believed that writing the compiler, its top-level theorems, and
their premises ourselves would be more efficient than auditing the
generated code and proofs, while developing the detailed understanding
needed to validate our specifications and defend the guarantees
established by our proofs.

\section{\sys}
\label{sec:compiler}

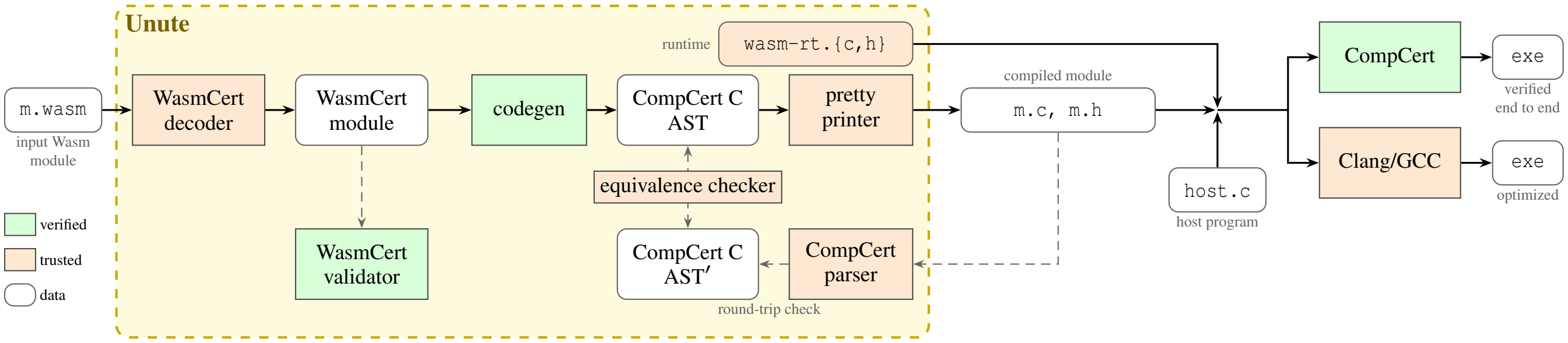
\begin{figure*}[t]
  \centering
  \definecolor{sysfg}{RGB}{204,170,0}%
\definecolor{sysbg}{RGB}{254,250,222}%
\definecolor{systext}{RGB}{120,98,0}%
\begin{tikzpicture}[
    x=1cm, y=1cm,
    font=\scriptsize,
    every node/.style={align=center},
    tool/.style={draw=black!70, minimum height=0.8cm, inner sep=2pt, anchor=west,
            minimum width=#1 cm},
    tool/.default=1.4,
    verified/.style={tool=#1, fill=green!15},
    verified/.default=1.4,
    trusted/.style={tool=#1, fill=orange!18},
    trusted/.default=1.4,
    data/.style={draw=black!60, fill=white, rounded corners=3pt, minimum height=0.8cm,
            inner sep=2pt, anchor=west, minimum width=#1 cm},
    data/.default=1.4,
    file/.style={data=#1, minimum height=0.5cm, font=\scriptsize\ttfamily},
    file/.default=1.4,
    flow/.style={-{Stealth[length=4pt]}, semithick},
    check/.style={-{Stealth[length=3.5pt]}, black!60, densely dashed},
    note/.style={font=\tiny, text=black!60, inner sep=1pt},
    ]
    \def\yb{-1.75} %

    \node[file=1.1]      (wasm)  at (0, 0)     {m.wasm};
    \node[note, anchor=north] at (wasm.south) {input Wasm\\module};
    \node[trusted=1.5]   (dec)   at (1.45, 0)  {WasmCert\\decoder};
    \node[data=1.5]      (wmod)  at (3.3, 0)   {WasmCert\\module};
    \node[verified=1.3]  (dt)    at (5.3, 0)   {codegen};
    \node[data=1.6]      (ast)   at (6.95, 0)  {CompCert C\\AST};
    \node[trusted=1.4]   (pp)    at (8.9, 0)   {pretty\\printer};
    \node[file=2.2]      (cfile) at (10.85, 0) {m.c, m.h};
    \node[note, anchor=south] at (cfile.north) {compiled module};

    \draw[flow] (wasm) -- (dec);
    \draw[flow] (dec) -- (wmod);
    \draw[flow] (wmod) -- (dt);
    \draw[flow] (dt) -- (ast);
    \draw[flow] (ast) -- (pp);
    \draw[flow] (pp) -- (cfile);

    \node[verified=1.5] (val) at (wmod.west |- 0, \yb) {WasmCert\\validator};
    \draw[check] (wmod) -- (val);

    \node[trusted=1.4] (parse) at (pp.west |- 0, \yb)  {CompCert\\parser};
    \node[data=1.6]    (ast2)  at (ast.west |- 0, \yb) {CompCert C\\AST$'$};
    \draw[check] (cfile.south) |- (parse.east);
    \draw[check] (parse) -- (ast2);
    \draw[check, {Stealth[length=3.5pt]}-{Stealth[length=3.5pt]}] (ast) -- node[fill=orange!18, draw=black!70, solid, text=black, inner sep=2pt] {equivalence checker} (ast2);
    \node[note, anchor=north] at ($(ast2.south)!0.5!(parse.south)$) {round-trip check};

    \node[file=2.2, fill=orange!18, anchor=east] (rt) at (pp.east |- 0, 0.75) {wasm-rt.\{c,h\}};
    \node[note, anchor=east] at (rt.west) {runtime\ };

    \coordinate (usb) at ([yshift=-0.25cm]ast2.south);
    \coordinate (ust) at (dec.west |- rt.north);
    \begin{scope}[on background layer]
        \node[draw=sysfg, dashed, thick, rounded corners=4pt, fill=sysbg, inner sep=5pt,
            fit=(dec)(pp)(rt)(val)(ast2)(parse)(usb)(ust)] (us) {};
    \end{scope}
    \node[anchor=north west, font=\footnotesize\bfseries, text=systext, inner sep=3pt] at (us.north west) {\sys};

    \coordinate (P) at ([xshift=0.7cm]cfile.east);
    \coordinate (F) at ([xshift=0.8cm]P);
    \node[file=1.1, anchor=north] (host) at ([yshift=-0.65cm]P) {host.c};
    \node[note, anchor=north] at (host.south) {host program};
    \draw[flow, shorten >=0.6pt] (cfile.east) -- (P);
    \draw[flow, shorten >=0.6pt] (rt.east) -| (P);
    \draw[flow, shorten >=0.6pt] (host.north) -- (P);
    \draw[semithick] (P) -- (F);

    \node[verified=1.6] (ccomp) at ([xshift=0.35cm, yshift=0.6cm]F)  {CompCert};
    \node[trusted=1.6]  (clang) at ([xshift=0.35cm, yshift=-0.6cm]F) {Clang/GCC};
    \node[file=0.8]     (exe1)  at ([xshift=0.35cm]ccomp.east) {exe};
    \node[file=0.8]     (exe2)  at ([xshift=0.35cm]clang.east) {exe};
    \node[note, anchor=north] at (exe1.south) {verified\\end to end};
    \node[note, anchor=north] at (exe2.south) {optimized};
    \draw[flow] (F) |- (ccomp);
    \draw[flow] (F) |- (clang);
    \draw[flow] (ccomp) -- (exe1);
    \draw[flow] (clang) -- (exe2);

    \node[verified=0.35, minimum height=0.25cm, label={[note, text=black]right:verified}] at (0, -1.3) {};
    \node[trusted=0.35, minimum height=0.25cm, label={[note, text=black]right:trusted}] at (0, -1.7) {};
    \node[data=0.35, minimum height=0.25cm, label={[note, text=black]right:data}] at (0, -2.1) {};

\end{tikzpicture}
  \caption{\textit{The \sys compilation pipeline:}
    \sys (yellow box) parses a Wasm module with WasmCert's decoder,
    type-checks it with WasmCert's verified validator, and compiles it to a
    CompCert C AST with its verified code generator.
    A round-trip-checked pretty printer then emits the AST as C (\texttt{m.c}
    and \texttt{m.h}).
    The emitted C, \sys's runtime (\texttt{wasm-rt}), and the host program are
    compiled together, either with CompCert for an executable verified end to
    end, or with Clang or GCC for an optimized one.
    }
  \label{fig:pipeline}
\end{figure*}

We now describe \sys, our new verified Wasm-to-C compiler, which targets the
Wasm~1.0 standard and follows the design goals outlined in
\S\ref{subsec:design-goals}.
Before describing how we prove \sys correct (\S\ref{sec:theorem}), we first
give an overview of \sys and the C code it generates, since our theorems relate
the Wasm module to this code.
\sys is written in Rocq and is extracted to OCaml to get a compiler binary.
Following our lessons from \yolo~(\S\ref{sec:yolocert}), we wrote the initial
compiler (\mvpcompilerloc of Rocq) and all of its theorem statements by hand,
and used agents to write the proofs (\S\ref{sec:discussion}).

As Figure~\ref{fig:pipeline} shows, \sys first parses \texttt{.wasm} files into
WasmCert's module representation and validates them, using the decoder and
verified type-checker of WasmCert-Coq~\cite{watt2021wasmcert} (WasmCert's Rocq
mechanization).
\sys then translates WasmCert instructions into a CompCert C AST.
This lets us prove \sys correct directly against the existing
WasmCert~\cite{watt2021wasmcert} and CompCert~\cite{leroy2009backend} semantics
(\S\ref{sec:theorem}).
Finally, \sys pretty-prints the AST to C, which can be compiled with CompCert
for an executable verified end to end, or with an optimizing compiler like Clang
or GCC for performance (\S\ref{sec:eval:perf}).
We describe how we check the printed C, and the risks of using
Clang or GCC, in \S\ref{sec:theorem:tests}.
\sys's main challenge is that C leaves undefined many behaviors that Wasm
defines exactly, such as out-of-bounds accesses, division by zero, oversized
shifts, and float-to-int conversions.
\sys's C must never trigger them: CompCert's semantics get stuck on
undefined behavior, and GCC and Clang may compile it arbitrarily.

Figure~\ref{fig:wasm2c-get} shows the C code \sys generates for the module in
Figure~\ref{fig:wasm-example} and a host that uses it.
The structure of this code is standard and follows other
(unverified) Wasm-to-C compilers like \wasmc; we explain it here for
completeness.

\begin{figure}[!t]
  \begin{subfigure}{\columnwidth}
    \mintedfrozenblock{xleftmargin=0pt, fontsize=\scriptsize}{\input{minted-frozen/cfile-3.tex}}
    \caption{C generated by \sys (simplified).}
    \label{fig:wasm2c-get-gen}
  \end{subfigure}

  \medskip
  \begin{subfigure}{\columnwidth}
    \mintedfrozenblock{xleftmargin=0pt, fontsize=\scriptsize}{\input{minted-frozen/cfile-4.tex}}
    \caption{A host that provides the \texttt{log} function and calls
    \texttt{get}.}
    \label{fig:wasm2c-get-host}
  \end{subfigure}
  \caption{Compiling the module in Figure~\ref{fig:wasm-example} with \sys.}
  \label{fig:wasm2c-get}
\end{figure}

\para{Module instances}
\sys represents a module instance as a C struct, \texttt{w2c\_mod}.
The C names are derived from the module's file name (\texttt{mod.wasm}).
The struct holds the instance's state, such as \texttt{w2c\_inst\_mem}---a
struct containing a pointer to the linear memory's bytes and its current
size---and \texttt{w2c\_inst\_tables}---a struct containing Wasm's indirect
function tables.
It also holds a reference (\texttt{w2c\_env\_instance}) to a struct provided by
the host program containing any state the host wants available during callbacks
from Wasm modules to host-provided functions like \texttt{w2c\_env\_log}.

\para{Functions}
\sys compiles each Wasm function into a C function with a mangled name to
prevent any naming collisions (\texttt{get} becomes \texttt{w2c\_mod\_get}).
Each C function takes a pointer to the Wasm instance as its first parameter,
followed by the remaining function parameters.
\sys translates Wasm functions imported from the host (\texttt{w2c\_env\_log} in
this example) into C function declarations without a definition (the host program
is responsible for providing a function body with the matching signature).

\para{Instructions}
\sys translates Wasm operations that use stack operands into statements that use
local variables representing the stack slots (\texttt{s\_i32\_0} in this
example).
In bounds-check mode (Figure~\ref{fig:wasm2c-get-gen}), \sys translates memory
operations like loads into an explicit bounds check (computed in 64 bits so the
addition cannot overflow) followed by an access to the linear memory's bytes; in
guard-page mode (described later in this section), it omits the check and lets
out-of-bounds accesses fault in hardware.
Note that the load uses \texttt{memcpy} to copy the bytes into a scratch
variable (\texttt{scratch\_u32}), since Wasm allows unaligned loads/stores but C
does not.

\para{Using a compiled module}
Figure~\ref{fig:wasm2c-get-host} shows a host using the module.
It defines \texttt{struct w2c\_env} and the imported function
\texttt{w2c\_env\_log}, and instantiates the module by passing
\texttt{wasm2c\_mod\_instantiate} an uninitialized instance struct and the
host's \texttt{w2c\_env}.
Instantiation allocates the linear memory and initializes the instance's memories, tables, and globals.
The host can then call exported functions on the instance.
Here, the host stores \texttt{0xdeadbeef} at address 16 of the module's memory and calls \texttt{get(16)}, which calls \texttt{log} (incrementing \texttt{env.calls}) and returns \texttt{0xdeadbeef}.
A call that tries to read past the end of the module's one-page (64\,KiB)
memory, such as \texttt{get(65536)}, would trap.
A trap does not return to the caller: \texttt{wasm\_rt\_trap} \texttt{longjmp}s back to the trap handler the host set up with \texttt{setjmp} (or aborts the process if, as here, the host has not set up a handler).
Finally, \texttt{wasm2c\_mod\_free} releases the instance's memory.

\para{Compilation modes}
Like most production compilers, \sys has two modes for keeping linear memory accesses in bounds.
In \emph{bounds-check} mode, the compiler inserts explicit bounds checks for every linear memory access.
If an access is out of bounds, the program calls \texttt{wasm\_rt\_trap}.
In \emph{guard-page} mode, \sys omits these checks.
Instead, the runtime reserves 8\,GiB of address space for each linear memory
and leaves everything past the memory's current size unmapped (a Wasm address
and its offset are each 32 bits, so no access can reach further).
An out-of-bounds access thus hits an unmapped page and faults, and the fault
handler calls the same \texttt{wasm\_rt\_trap} as in bounds-check mode.
\sys cannot emit these accesses directly in C, though, since an out-of-bounds
access is undefined behavior in C even when the hardware would fault.
It thus emits each load and store as a call to a runtime helper, which we
treat as an external function with a specification: read or write when
$\mathit{addr} + \kappa \le \mathit{size}$ (where $\kappa$ is the access width),
and trap otherwise.
We trust that the implementation meets this specification.

\section{Proving Correctness and Security}
\label{sec:theorem}
\sys emits a compiled module that is used in two steps:
the host program first \emph{instantiates} the module,
then \emph{calls} the module's exported functions.
For both operations, we prove two properties of the generated C code:
\emph{semantic correctness}, which says that the compiled code behaves as described by the original Wasm module,
and \emph{isolation}, which says that the compiled code only accesses memory within the module's sandboxed region.
We first describe the high-level properties we must prove about \sys and the
framework used to prove them (\S\ref{sec:theorem:behavior},
\S\ref{sec:theorem:lts}).
Then, we present our theorems for instantiation, function calls,
and isolation (\S\ref{sec:theorem:semthm}, \S\ref{sec:theorem:sandbox}).
Finally, we describe the guarantees we obtain for the parts of \sys's pipeline
that our theorems do not cover (\S\ref{sec:theorem:tests}).

\subsection{What correctness means}
\label{sec:theorem:behavior}
To prove that \sys is semantically correct, we must show that the compiled
code preserves the \emph{behavior} of the
original Wasm module.
A program's observable behavior is one of: converging with a trace,
diverging with a (possibly infinite) trace, or going wrong (\ie getting stuck in a
non-final state).

CompCert uses this same notion of semantic correctness when verifying
each optimization pass of the compiler~\cite{leroy2009backend}.
Specifically, CompCert uses \emph{backward simulation},
which states that \emph{every} behavior of the target program is a behavior
of the source program.
Even if the compiled program is nondeterministic (e.g., allows multiple
evaluation orders), every behavior it exhibits is allowed by the source program.

Rather than define our own notion of semantic preservation, we reuse CompCert's
backward simulation, extended with a postcondition on final states
(\S\ref{sec:theorem:lts}).
We aim to reuse definitions from CompCert wherever possible, as it greatly
simplifies stating our theorems.
Interestingly, the agents building \yolo did not take this approach, instead
inventing their own simulation framework.

\para{Backward simulation}
CompCert's backward simulation is defined over the semantics of a source and
target language, expressed as labeled transition systems (LTSs).
An LTS consists of a step relation and two predicates on states.
The step relation $s \xrightarrow{t} s'$ says that state $s$ steps to
state $s'$ while emitting a trace $t$ of observable events.
The predicates $\mathit{initial}$ and $\mathit{final}$ identify the
initial states from which execution can begin and the final states
at which execution terminates.
Intuitively, an LTS gives semantic meaning to the execution of a
single program via a reduction on states and a corresponding trace.

Formally, we write $L \Downarrow B$ when a program whose semantics are defined
by LTS $L$ exhibits behavior $B$, and we write
$L_S \succeq L_T$ when there is a backward simulation from the source $L_S$ to the target $L_T$.
For correctness, we also require that source programs do not go wrong,
written $\mathit{Safe}(L_S)$.
For Wasm, we establish this using type soundness (progress and
preservation).
CompCert's backward simulation then gives us:
\[
    L_S \succeq L_T \land \mathit{Safe}(L_S)
    \implies
    \forall B,\ L_T \Downarrow B \implies L_S \Downarrow B.
\]
This says that if there is a backward simulation between the source
and the target, then every behavior of the target is allowed by the source
semantics.
To use this, we first define LTSs that describe the semantics of the
source and target programs (\S\ref{sec:theorem:lts}), then prove backward simulation
between them, and finally establish the safety of the source LTS.

\para{Extending with a postcondition}
Though CompCert's notion of backward simulation is sufficient to establish
behavioral refinement between complete programs, it does not
capture the properties we need when reasoning about individual
module operations.
In particular, CompCert considers a program's observable behavior
to include its termination status, trace, and exit code.
In our setting, however, instantiation and function calls return to the host
rather than exiting, so their exit code is always~$0$.
The exit-code check therefore holds trivially and says nothing about the value
returned by a function or the state produced by instantiation.
We therefore extend CompCert's backward simulation with a
postcondition that explicitly relates the final states of the
source and target executions.
Our backward simulation with postcondition implies
CompCert's original backward simulation, while additionally
ensuring that related executions satisfy the postcondition upon
termination.
We can therefore use CompCert's behavioral refinement theorem directly with the
postcondition:
\[
    L_S \succeq_{\mathit{post}} L_T
    \land \mathit{Safe}(L_S)
    \implies
    \forall B,\;
    L_T \Downarrow B \implies L_S \Downarrow B.
\]
We use this relation to establish semantic correctness of both
module instantiation and exported function calls.

\subsection{Defining the LTSs and their relation}
\label{sec:theorem:lts}
\begin{figure*}[t]
    \centering
    \begin{tikzpicture}[
    x=1cm, y=1cm,
    font=\scriptsize,
    every node/.style={inner sep=0pt, outer sep=0pt},
    cell/.style={draw=black!60, minimum height=0.46cm, anchor=west, align=left,
            inner xsep=3pt, text width=#1 cm - 6pt},
    cell/.default=2,
    wasm/.style={cell=#1, fill=blue!7},
    whd/.style={cell=#1, fill=blue!18},
    hd/.style={cell=#1, fill=black!12},
    fld/.style={cell=#1, fill=white},
    val/.style={cell=#1, draw=black!50, dashed},
    title/.style={anchor=south west, font=\footnotesize\bfseries},
    ptr/.style={-{Stealth[length=3.5pt]}, semithick},
    rel/.style={black!50, densely dashed},
    dot/.style={circle, fill=black, minimum size=2.4pt, inner sep=0pt},
    ]
    \def\rh{0.56}
    \newcommand*{\hlbox}[1]{{\setlength{\fboxsep}{1pt}\colorbox{green!20}{\strut#1}}}
    \newcommand*{\row}[1]{-#1*\rh}
    \def\xw{0}     \def\ww{4.3}  %
    \def\xwi{0.35} \def\wwi{3.95} %
    \def\xg{4.3}   \def\xge{5.2} %
    \def\xi{5.2}   \def\wi{3.0}  %
    \def\xii{5.55} \def\wii{2.65} %
    \def\xo{8.55}  \def\wo{3.6}  %
    \def\xd{12.5}  \def\wdd{3.3} %

    \node[title] at (\xw, 0.1) {Wasm store $S$};
    \node[title] at (\xi, 0.1) {C memory $M$};

    \node[whd=\ww] (winst) at (\xw, \row{0.5}) {module instance $\mathit{inst}_W$};
    \node[wasm=\wwi] at (\xwi, \row{1.5}) {$m$: memory $[b_0\,b_1\,b_2 \ldots]$};
    \node[wasm=\wwi] at (\xwi, \row{2.5}) {$t$: table $[\hlbox{$\mathsf{ref}\ a_1$},\ \mathsf{ref.null}]$};
    \node[wasm=\wwi] at (\xwi, \row{3.5}) {$g_0$: global \texttt{i32} $= 7$ \hfill defined};
    \node[wasm=\wwi] at (\xwi, \row{4.5}) {$g_1$: global \texttt{i64} \hfill imported};
    \node[wasm=\wwi] (wa1) at (\xwi, \row{5.5}) {$a_1$: function \hfill defined};

    \draw[black!60] (\xw+0.17, \row{0.5}-0.23) -- (\xw+0.17, \row{5.5});
    \foreach \r in {1.5, 2.5, 3.5, 4.5, 5.5}
    \draw[black!60] (\xw+0.17, \row{\r}) -- (\xwi, \row{\r});

    \foreach \r in {0.5, 1.5, 2.5, 3.5, 4.5, 5.5} {
            \draw[rel] (\xg, \row{\r}) -- (\xge, \row{\r});
            \node[fill=white, inner sep=1pt] at ({(\xg+\xge)/2}, \row{\r}) {$\approx_{\mathcal{A}}$};
        }

    \node[hd=\wi]  (iota) at (\xi, \row{0.5}) {\mbox{$\ell_{\mathit{inst}}$: instance struct}};
    \node[fld=\wii] (imem) at (\xii, \row{1.5}) {\texttt{mem}};
    \node[fld=\wii] (itab) at (\xii, \row{2.5}) {\texttt{tables}};
    \node[fld=\wii] (ig0)  at (\xii, \row{3.5}) {$\ell_{g_0}$: \texttt{g0} $= 7$};
    \node[fld=\wii] (ig1)  at (\xii, \row{4.5}) {\texttt{g1}};
    \draw[black!60] (\xi+0.17, \row{0.5}-0.23) -- (\xi+0.17, \row{4.5});
    \foreach \r in {1.5, 2.5, 3.5, 4.5}
    \draw[black!60] (\xi+0.17, \row{\r}) -- (\xii, \row{\r});
    \node[val=\wi] (fv)   at (\xi, \row{5.5}) {\hlbox{$\langle \mathit{tag}_1, \texttt{wrap\_f1}, \ell_{\mathit{inst}} \rangle$}};

    \node[hd=2.6]  (memh) at (\xo, \row{1.5}) {\mbox{$\ell_m$: \texttt{wasm\_mem\_t}}};
    \node[fld=1.0]  (mem)  at (\xo+2.6, \row{1.5}) {\texttt{data}};
    \node[hd=2.6]  (tabh) at (\xo, \row{2.5}) {\mbox{$\ell_t$: \texttt{wasm\_table\_t}}};
    \node[fld=1.0]  (tab)  at (\xo+2.6, \row{2.5}) {\texttt{data}};
    \node[hd=\wo]   (g1)   at (\xo, \row{4.5}) {$\ell_{g_1}$: \texttt{i64} \hfill (exporter's)};
    \node[fld=1.9]  (wf1)  at (\xo, \row{5.5}) {\hlbox{\texttt{wrap\_f1}}};
    \node[fld=1.7]  (f1)   at (\xo+1.9, \row{5.5}) {\texttt{w2c\_f1}};

    \node[fld=\wdd] (dat) at (\xd, \row{1.5}) {$b_0\,b_1\,b_2 \ldots$};
    \node[fld=\wdd] (fr0) at (\xd, \row{2.5}) {$[0]$ \hlbox{$\langle \mathit{tag}_1, \texttt{wrap\_f1}, \ell_{\mathit{inst}} \rangle$}};
    \node[fld=\wdd] (fr1) at (\xd, \row{3.5}) {$[1]$ $\langle 0, \texttt{NULL}, \texttt{NULL} \rangle$};

    \foreach \src/\dst in {imem/memh, itab/tabh, ig1/g1, mem/dat, tab/fr0} {
            \node[dot] (s) at ([xshift=-5pt]\src.east) {};
            \draw[ptr] (s) -- ([xshift=-2pt]\dst.west);
        }
    \draw[ptr, black!50] (fv.east) -- ([xshift=-2pt]wf1.west);

\end{tikzpicture}
    \caption{The relation $\texttt{inst\_rel}$ for an example instance.
    The address map $\mathcal{A}$ maps each object in the Wasm store $S$
    (right) to the C location that represents it in memory $M$ (left).
    \texttt{inst->mem} and \texttt{inst->tables} point to $\ell_m$ and
    $\ell_t$, whose contents match $m$ and $t$.
    The defined global $g_0$ is stored inside the struct, while the imported
    global $g_1$ is a pointer into the exporting instance's storage.
    The table entry $\mathsf{ref}\ a_1$ corresponds to the C funcref
    $\langle \mathit{tag}_1, \texttt{wrap\_f1}, \ell_{\mathit{inst}} \rangle$,
    which records the function's type, a wrapper that calls its body
    \texttt{w2c\_f1}, and the instance it belongs to (highlighted).}
    \label{fig:state-rel}
\end{figure*}
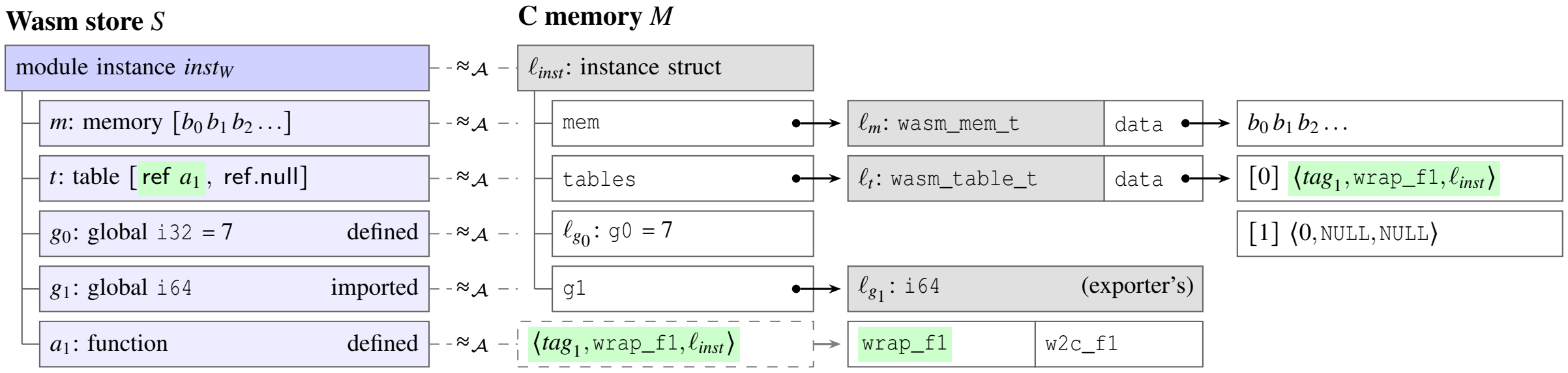
To apply backward simulation to \sys,
we must instantiate it with two LTSs, $L_W$ for WasmCert's semantics and $L_C$ for CompCert's,
and with the relation $\mathit{post}$ between their states.
We define each in turn.

\para{WasmCert LTS}
An LTS needs a step relation that emits a trace of observable events, along
with $\mathit{initial}$ and $\mathit{final}$ predicates.
WasmCert already defines a step relation over a module's
state~\cite{watt2021wasmcert}, but its steps do not emit traces.
We therefore extend it so that steps emit events when the module calls
a \emph{host function}: a function the module does not define itself, such as
one imported from the host program in C or from another Wasm module.
Host calls are the only way a Wasm module interacts with the outside world.
Each such call emits an event recording the function called, its arguments,
and its result; every other step emits an empty trace.
Backward simulation compares the traces of $L_W$ and $L_C$, so we represent
each host call using one of CompCert's existing event types.
For example, a returning host call emits a \texttt{syscall} event carrying
the function's name, arguments, and result.

Finally, we define predicates for the initial and final states of $L_W$.
The initial state depends on whether we are reasoning about module
instantiation or a function call: instantiation starts from a module
and the values supplied for its imports, while a function call
starts from an existing instance and invokes one of its functions with arguments.
In both cases, a state is final when execution has reduced to a sequence of
values representing the result or to $\mathsf{trap}$, with exit code $0$.

\para{CompCert LTS}
CompCert already defines an LTS for CompCert C, \texttt{Csem}.
However, \texttt{Csem} defines whole-program execution, starting at
\texttt{main} with the program's global memory.
This does not match the library-style code generated by \sys,
whose functions are called by the host with arguments and an existing memory.
We therefore define a variant of \texttt{Csem} that describes the execution of an
individual function $f$ in program $p$, with arguments $\vec{c}$ and initial memory $M$.
Execution begins with a call to $f$ and ends when the function returns
or is about to call \texttt{wasm\_rt\_trap}.
The latter corresponds to a Wasm trap: while Wasm execution traps
directly, compiled C signals a trap by calling \texttt{wasm\_rt\_trap}.
We therefore stop before executing the handler, whose implementation
has no counterpart in Wasm.
As with $L_W$, every final state of $L_C$ has exit code $0$.
Steps follow \texttt{Csem}, except that no step is taken from a final
state about to call \texttt{wasm\_rt\_trap}, and external calls that trap
instead step directly to a call to \texttt{wasm\_rt\_trap}.

\para{Relating the LTSs}
The postcondition $\mathit{post}$ (\S\ref{sec:theorem:behavior}) relates
Wasm and C states.
Since the host instantiates a module once and then calls its exports
repeatedly, the state each operation leaves behind is the state the next one
starts from; the relation must capture everything a later call
could observe.
We define this relation, $\texttt{inst\_rel}$, which holds when a C memory
and a Wasm store represent the same module instance: their linear memories,
tables, and globals correspond, even though C lays them out differently.
WasmCert refers to objects by abstract addresses into the store, whereas C
refers to them by memory locations, so $\texttt{inst\_rel}$ is parameterized
by an \emph{address map} that records the C location of each
Wasm object, including objects owned by other instances that this module
imports.
$\mathcal{A}$ is a proof construct and does not exist at runtime.
\Cref{fig:state-rel} illustrates this relation for an example instance.

\subsection{Semantic correctness theorems}
\label{sec:theorem:semthm}
With the LTSs and \texttt{inst\_rel} in place, we can state the top-level
correctness theorems for instantiation and function calls, and compose them by
matching the postcondition of each with the precondition of the next.

\para{Instantiation}
Instantiation creates a new module instance, including its memories, tables,
globals, and functions, and the C implementation must allocate corresponding
objects.
The precondition to our instantiation theorem requires that
WasmCert can instantiate the module in a well-typed store,
and that the imports the host supplies to C correspond to those it supplies to Wasm,
with imported functions behaving like their Wasm counterparts.
It also requires that the \sys runtime behaves as specified, \eg \texttt{calloc}
returns zeroed memory.
The postcondition states that either both executions return or both trap (\eg
because a data segment does not fit in memory), and the resulting
states are related by \texttt{inst\_rel}.
\begin{theorem}[Instantiation]
    \label{thm:inst}
    Let $m$ compile to $p$.
    If $\mathit{Pre}_{\mathit{inst}}$ holds, then every behavior of instantiating $p$ in C
    is a behavior of instantiating $m$ in Wasm.
    Moreover, when both finish, either both trapped, or the resulting C memory and
    Wasm instance are related by \texttt{inst\_rel}.
\end{theorem}

\para{Function calls}
The function call theorem starts where instantiation,
or another function call, leaves off: its
precondition requires that \texttt{inst\_rel} relates the C and Wasm
instances.
It also requires that the C function and arguments correspond to the Wasm
function and arguments being invoked (the function may be imported from
another instance, in which case it runs with that instance's struct), that
host functions behave like their Wasm counterparts, and that the host's
memories can grow up to their limits, along with the memory and runtime
assumptions of instantiation.
The postcondition states that either both executions return related results
or both trap, and that \texttt{inst\_rel} holds afterward in either case:
after a trap, Wasm and C both keep the effects that happened before it.
\begin{theorem}[Function call]
    \label{thm:call}
    If $\mathit{Pre}_{\mathit{call}}$ holds (in particular, \texttt{inst\_rel} relates
    the current C and Wasm instances), then every behavior of calling the compiled
    function in C is a behavior of calling the Wasm function.
    Moreover, when they finish, they either both returned related results or
    both trapped, and \texttt{inst\_rel} still holds.
\end{theorem}
The full definitions of both theorems, including their technical conditions, are in \Cref{sec:appendix:defs}.

\para{Composing the theorems}
Together, these theorems cover an entire host session.
When instantiation returns, its postcondition establishes exactly the instance relation
required by the function call theorem.
Each subsequent call re-establishes that relation, whether it returns or traps.
Thus, the theorems compose across instantiation followed by any sequence of exported function calls.

\subsection{Isolation}
\label{sec:theorem:sandbox}
As \Cref{sec:background} describes, Wasm isolates each module by design, but
a compiler bug, such as a missing bounds check, can let compiled code read or
corrupt host memory.
\Cref{thm:inst,thm:call} alone do not rule this out.
They establish \texttt{inst\_rel}, which relates only the Wasm module's memory
but says nothing about memory outside the module.
Consequently, code compiled by \sys could read or corrupt the host's heap
while still satisfying the original theorems, as long as the trace and the
instance's state come out right.
We therefore prove stronger versions of both theorems that also
constrain the memory accessible to compiled code.

Here, again, we leverage CompCert's abstractions.
CompCert's memory model associates each block of memory with permissions
that determine whether it can be read or written.
An execution gets stuck if it attempts an access without the
required permission.
We leverage this mechanism to restrict the memory accessible to
compiled code, without introducing a separate memory model.
Compiled code may access two kinds of memory:
\emph{sandbox} memory, the Wasm objects reachable from the instance,
and \emph{owned} memory, the blocks it allocates itself, such as its stack
frames and the memory and table created during instantiation.
All other memory belongs to the host.
We formalize this with a sandboxed LTS, which admits a step of compiled code
only if the step can be replayed in a view of memory where only sandbox and
owned memory have permissions.
\begin{theorem}[Isolation]
    \label{thm:sandbox}
    Under the preconditions of \Cref{thm:inst,thm:call}, every behavior of the C
    execution, with memory restricted to sandbox and owned memory, is a behavior
    of the Wasm execution, with the same postconditions.
\end{theorem}

Host calls execute unrestricted; we assume they are
well-behaved, meaning they do not corrupt
the Wasm module's memory.
Because \Cref{thm:sandbox} holds for this LTS,
whenever the Wasm execution is safe, the compiled code never gets stuck, and
so never accesses memory outside its sandbox.

\subsection{Validating AST-to-binary compilation}
\label{sec:theorem:tests}
Our theorems cover the output of \sys only up to the CompCert C AST;
the remaining steps of the pipeline (\Cref{fig:pipeline}),
printing the AST to C and compiling it,
are outside their scope and could cause the resulting
executable to behave differently from the program we proved correct.
We describe the risks introduced by each step and how we mitigate them.

\para{Printing}
To generate a C file from the AST, we implemented a pretty printer.
A bug here could produce C whose semantics differ from the AST.
To rule this out, \sys uses translation validation~\cite{necula2000translation}:
it parses the printed C with CompCert's front end and checks that the
resulting AST equals the original, up to minor normalizations such
as identifier renaming.
\sys rejects the compilation if the check fails.

\para{CompCert C vs.\ ISO C}
Our theorems are stated against CompCert C on x86\_64, but in practice the output of \sys can be compiled with Clang or GCC.
These compilers agree with CompCert on programs whose behavior ISO C fully defines, but may do anything with undefined behavior.
Most undefined behavior in ISO C is also undefined in CompCert C, where executing it causes the program to get stuck.
Our backward simulation rules this out: the emitted C program can never get stuck, and therefore never triggers this class of undefined behavior.
For the undefined behavior that CompCert does define (e.g., that signed multiplication overflows), we run UBSan across the entire spec test suite and check that it reports nothing.

\para{Specification compliance}
To stress-test the compiler and the entire pipeline, we use the Wasm 1.0 spec
tests from the \texttt{w3c-1.0} branch of the WebAssembly spec repository on GitHub.
We built a test harness that extracts the assertions from the suite's \texttt{.wast} files and checks them against the compiled C.
Of the 18,551 test cases, \sys passes all 17,961 that it runs.
We skip the remaining 590 because they test text-format parsing or module
linking, which \sys does not support.
We run the tests both with and without guard pages, and use ASan to catch memory corruption in the emitted code.

\section{From verified to trustworthy}
\label{sec:discussion}

We now describe how we gained further confidence in \sys beyond its proofs: our development process, vacuity checks, and a harness for finding bugs in Wasm runtimes.

\subsection{Use of agents in verification}

A fundamental issue in \yolo was that auditing the theorems was at odds with our development methodology:
a large part of the specification depends on the design and implementation of the compiler itself.
We therefore wrote the compiler and its theorems by hand, and used agents only to prove them.

\para{Handwritten compiler and theorems}
We implemented the initial version of \sys by hand, sufficient to run Wasm modules and give us a concrete understanding of the compiler.
Once we had a working compiler, we wrote the correctness theorems.
To mitigate the risk of human error, all handwritten code, including the compiler and the theorem statements, was reviewed by at least one other project member---and by an agent.

\para{Agent-written proofs}
We used agents to write the proofs for the handwritten theorems.
An agent stuck on a proof, however, could weaken the theorem to make it provable.
To prevent this, we state each theorem as a \texttt{Prop}-valued \texttt{Definition} in a separate file that agents cannot edit,
and a handwritten file checks that each proof has exactly the stated type and, using \texttt{Print Assumptions}, that it relies only on standard axioms.

\para{Revising theorems}
As is common when proving theorems by hand, our initial theorems needed small modifications to be provable.
When the agent got stuck, we had it produce a small, machine-checked counterexample to the theorem, which pointed us to the missing hypothesis.
Most of these made explicit what the informal spec assumed about the C execution environment or ruled out behaviors that the CompCert and WasmCert models allow but real executions do not.
The agent often suggested hypotheses to add to the theorem.
Even at this stage where the agent had access to the working compiler and theorems in the desired shape, it still suggested hypotheses that would have incorrectly modeled the C execution environment and tried to add two overlapping assumptions.
Catching these relied on a deep understanding of the theorems, which unlike for \yolo, was straightforward: we wrote them ourselves.
To preserve this invariant, we therefore made every change to our theorems by hand and reviewed each one as carefully as we had the first versions.

\subsection{Checking for vacuity}
\label{sec:trust:vacuity}
As we learned with \yolo, vacuous hypotheses are particularly insidious: a
theorem whose hypotheses cannot be satisfied is trivially true.
To ensure that our hypotheses are satisfiable, we prove a theorem stating that
any module compiled with \sys satisfies all the preconditions of backward
simulation.
While this discharges many of the preconditions for correctness, some hypotheses
must remain trusted.
Specifically, we cannot discharge assumptions about host functions (e.g.,
external calls don't corrupt linear memory) and the layout of underlying memory
(e.g., function blocks are read-only), because these depend on the host running
the emitted code.

A natural question is whether the same approach would have made \yolo
successful. We don't think so---vacuity is not simply proven or disproven, but is instead
an expression of a theorem's limitations.
Just as we relied on human discretion to determine that \sys's assumptions about
the host were reasonable, determining whether \yolo's assumptions are reasonable
requires an in-depth understanding of the compiler's structure and goals.
In our experience, judging these assumptions from their natural language
explanation has the issues as pen-and-paper proofs, it makes it all too easy to
miss subtle details that matter at the mechanization level.

\subsection{Harness for finding bugs in Wasm runtimes}
\label{sec:discussion:harness}

We built an agent harness for finding bugs in Wasm runtimes and ran it with Claude Mythos, a model with strong cybersecurity capabilities, on \sys as well as Wasmtime, wasm2c, WAMR, and Wasmi.
Each agent is tasked to produce a test case that exhibits a bug in the runtime and runs in a container with the runtime's source code and tools that execute test cases under different configurations (\eg compiler backend, target architecture, sanitizer builds) or differentially against a reference runtime.
These tools, not the model, decide whether a test case exhibits a bug.
Before reporting a finding, the agent must pass it to a verifier subagent with a fresh context, which reruns the test case and rejects known no-bugs.
An orchestrator runs many agents in parallel across source files and bug classes.
Using this harness, we found and reported 23 bugs across four Wasm runtimes: 15 in Wasmtime~\cite{anon-bug-wasmtime-01,anon-bug-wasmtime-02,anon-bug-wasmtime-03,anon-bug-wasmtime-04,anon-bug-wasmtime-05,anon-bug-wasmtime-06,anon-bug-wasmtime-07,anon-bug-wasmtime-08,anon-bug-wasmtime-09,anon-bug-wasmtime-10,anon-bug-wasmtime-11,anon-bug-wasmtime-12,anon-bug-wasmtime-13,anon-bug-wasmtime-14,anon-bug-wasmtime-15}, four in wasm2c~\cite{anon-bug-wasm2c-01,anon-bug-wasm2c-02,anon-bug-wasm2c-03,anon-bug-wasm2c-04}, three in WAMR~\cite{anon-bug-wamr-01,anon-bug-wamr-02,anon-bug-wamr-03}, and one in Wasmi~\cite{anon-bug-wasmi-01}.
Eleven of these bugs were assigned CVE IDs.

\section{Evaluation}
\label{sec:eval}

\noindent We evaluate \sys by asking four questions:
\begin{enumerate}[itemsep=0pt,parsep=0pt,topsep=2pt,leftmargin=*]
    \item What is the performance overhead of \sys?~(\S\ref{sec:eval:perf})
    \item What was the effort to build and fully verify \sys, as well as to add
    new optimizations/features?~(\S\ref{sec:eval:dev})
    \item How does \sys's TCB size compare to other verified Wasm compilers?~(\S\ref{sec:eval:tcb})
    \item Does \sys avoid other Wasm compilers' bugs?~(\S\ref{sec:eval:bug-detection})
\end{enumerate}

\para{Benchmark environment}
We run all experiments on an Intel Xeon Platinum 8160 with 96 cores and 1 TB of
RAM running Arch Linux (kernel 6.10.8).
To aid reproducibility, we pin all experiments to core 2 at 2.1 GHz with turbo
and hyperthreading off and transparent huge pages set to never.

\para{Compilers}
We extract \sys to OCaml with Rocq's standard extraction mechanism and compile
it, together with our pretty printer and validator, using \texttt{ocamlopt}.
We evaluate two configurations: \sysG uses guard-page mode
(\S\ref{sec:compiler}) and compiles the generated C code with Clang; \sysC uses
bounds-check mode and CompCert~3.18 (\texttt{-O}), so its assembly is produced
by verified compilers.

We compare \sys against two production Wasm compilers---wasm2c (WABT~1.0.42,
default guard-page mode), which Firefox uses for its RLBox
sandboxes~\cite{rlbox-moz-blog2}, and Wasmtime~50.0.1~\cite{wasmtime} in
ahead-of-time mode, which Fastly, Microsoft, and many others
use~\cite{wasmtime-adoption}---and two from academia: the Wasm-to-Rust rWasm
compiler and F*-verified provably safe vWasm, both from Bosamiya et
al.~\cite{rwasm}.
\sysG, \sysC, and wasm2c share a hand-written WASI implementation; the others
use their own.

Unless noted otherwise, we compile C to native code with Clang~18.1.8 and to
Wasm with wasi-sdk~15 (Clang~14.0.3); we use wasi-sdk~15 because \sys currently
accepts only Wasm~1.0 and wasi-sdk~15's prebuilt libc and libc++ contain only
Wasm~1.0 instructions.

\subsection{Performance Overhead}
\label{sec:eval:perf}
We evaluate \sys's performance on three benchmark suites:
PolyBench-C~\cite{polybench-c}, SPEC CPU2006, and the  Wasm-sandboxed Graphite
font library in Firefox~\cite{rlbox}.

On PolyBench-C and SPEC CPU2006, we compare all six Wasm builds against native.
For SPEC, we run the ref inputs of the benchmarks that work with wasm2c, as in
prior work~\cite{seguecg, hfi}.
We compile each benchmark to Wasm once (\texttt{-O2} for PolyBench,
\texttt{-O3} for SPEC), and every build compiles that same \texttt{.wasm}.
Native code and the C that \sysG and wasm2c emit are compiled at the same
levels; since Wasm forbids fused multiply-adds, all but native SPEC use
\texttt{-ffp-contract=off}.
All builds run with a 64\,MiB native stack as benchmarks like xalancbmk have
deep recursion.
For each benchmark, we take the median of 5 runs (PolyBench) or 3 runs (SPEC)
and normalize it to the native run time.

On the Firefox benchmark, we compare \sysG, our fastest configuration, to
wasm2c and rWasm to evaluate how a safe compiler performs in a production
setting.
Since Firefox sandboxes Graphite with RLBox~\cite{rlbox}, we wrote RLBox plugins
for \sysG and rWasm.
Firefox compiles Graphite to Wasm with its bundled Clang~21.1.8, and its wasm2c
sandbox uses features and optimizations that \sys lacks (e.g., SIMD, bulk
memory, and Segue~\cite{seguecg}). %
rWasm does not support SIMD, so it runs on a non-SIMD build of Graphite; \sys
uses the same build, lowered to Wasm~1.0 with Binaryen.

\begin{figure}[t]
    \centering
    \includegraphics[width=\columnwidth]{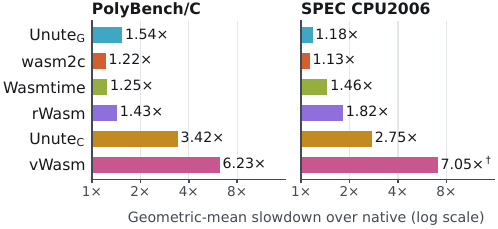}
    \caption{Geometric-mean run time relative to native on PolyBench-C and SPEC CPU2006
        (log scale; lower is better). $^\dagger$vWasm cannot compile gobmk and xalancbmk,
        so its SPEC geomean covers the remaining 7 benchmarks.}
    \label{fig:geomean}
\end{figure}

Figure~\ref{fig:geomean} reports the geomean of performance overheads of Wasm
compilers over native compilation for SPEC and PolyBench (individual results in
\Cref{sec:appendix:perf}).

\para{SPEC results}
On SPEC, \sysG runs at 1.18$\times$ native, comparable to the industrial
compilers: wasm2c runs at 1.13$\times$ and Wasmtime at 1.46$\times$.
rWasm, whose generated Rust is optimized by the unverified rustc, is slower than
\sysG by 1.82$\times$.
Among the provably safe compilers, \sysC runs at 2.75$\times$ native, which is
2.56$\times$ faster than vWasm.
vWasm cannot compile gobmk and xalancbmk, which exceed its parser's size
limits, so its SPEC results cover only 7 benchmarks.

\para{PolyBench results}
On PolyBench, \sysG runs at 1.54$\times$ native, against 1.22$\times$ for
wasm2c and 1.25$\times$ for Wasmtime.
This gap is uneven: \sysG is within 15\% of
wasm2c on 18 of the 30 kernels, but 1.3--2.2$\times$ slower on 12 dense
floating-point kernels (e.g., jacobi-1d, heat-3d, gemm).
This is because \sys implements WasmCert's deterministic NaN semantics, which
requires a check after every floating-point operation; wasm2c,
Wasmtime, rWasm, and vWasm return whatever NaN the hardware produces, as the
Wasm specification allows.
With a runtime that does not canonicalize NaNs (which is safe, but falls outside
our proofs), \sysG runs at 1.25$\times$ native, within 2\% of wasm2c's geometric
mean.
\sysC runs at 3.42$\times$ native, which is 1.82$\times$ faster than vWasm; we
did not measure the additional speedup from eliding NaN canonicalization for
\sysC.

\para{Firefox results}
The Firefox benchmark measures the time Firefox takes to reflow a page of
text set in a Graphite font, using a timer in the page itself.
Following~\cite{rlbox, rlbox-moz-blog2}, we load the page 100~times for each
build (native Graphite and Graphite sandboxed with \sysG, wasm2c, and rWasm),
discard the first 5~loads as warm-up, and report the median of the remaining
95 relative to native.
\sysG runs at 1.37$\times$ native, against 1.10$\times$ for wasm2c; this gap is
because \sys does not yet support features and optimizations that wasm2c uses,
such as Wasm's SIMD specification~\cite{wasmsimd} and Segue~\cite{seguecg}.
Our compiler, however, is 1.85$\times$ faster than rWasm (2.54$\times$);
rWasm is slower because each indirect call returns its results in a
heap-allocated vector.

\subsection{Development Effort}
\label{sec:eval:dev}
We built and verified \sys in under three months.
Three aspects of \sys kept this effort tractable:
(1)~we targeted Wasm~1.0, a relatively small language---\sys compiles $\sim$170
instructions, (2)~we reused existing mechanizations of Wasm and C semantics, and
(3)~we used agents to offload the task of writing proofs.

Because we build on WasmCert~\cite{watt2021wasmcert} and
CompCert~\cite{leroy2009backend}, we were able to implement the initial \sys
compiler by hand in \mvpcompilerloc of Rocq.
Of the three months, we spent about a month writing the top-level theorems and
the relations they are stated over, in about \mvpspecloc.
The proofs of these theorems (\proofloc) were written by agents (specifically,
Claude Opus 5.5 in Claude Code) in under a week for under \$1,000, broken down in
\Cref{tab:proof-time}.
During the proof sessions, we extended the original specifications with
$\sim$700\,LOC of hypotheses; we wrote every theorem statement but did not touch
the agents' proofs.
We later used agents to extend the compiler as well, bringing it to a modest
\compilerloc.

\begin{table}[t]
\centering
\footnotesize
\setlength{\tabcolsep}{4pt}
\caption{Time taken by the agent to prove the instantiation and function call theorems.
Hours are wall-clock time.
\emph{Agent active} is time with at least one agent running.
\emph{Agent-hours} count parallel work by subagents separately.}
\label{tab:proof-time}
\begin{tabular}{l r r r}
\toprule
                          & Instantiation & Function Call & Both  \\
\midrule
Agent active (h)          & 7.9           & 12.2                & 20.1  \\
Waiting on the author (h) & 19.7          & 119.0               & 138.6 \\
Elapsed (h)               & 27.5          & 131.2               & 158.8 \\
\midrule
Agent-hours (h)           & 11.3          & 24.7                & 36.0  \\
Author prompts            & 23            & 17                  & 40    \\
Session cost (USD)        & 280           & 622                 & 903   \\
\bottomrule
\end{tabular}
\end{table}

\para{Agent-driven optimizations}
The short time required to prove our top-level theorems makes it practical to
quickly add and verify new optimizations and features.

To test this, we had our agents implement a recent wasm2c
optimization~\cite{wasm2c-local-membase} and re-prove our existing theorems for
the (slightly more) optimized compiler.
Before this optimization, code generated by both wasm2c and \sys accessed
linear memory through the instance on every load and store (e.g.,
\texttt{inst->w2c\_inst\_mem} in Figure~\ref{fig:wasm2c-get-gen}).
Since any store to linear memory might (as far as the C compiler can tell)
modify the instance itself, the C compiler must generate code that reloads the
memory pointer and base address before every access.
The optimization, instead, copies these pointers into local variables at the
start of every function that accesses memory, allowing the C compiler to keep
them in registers.

Claude extended the compiler (with $\sim$130\,LOC) and proof ($\sim$1.9\,KLOC)
in $\sim$2.5 hours (94 minutes went to regenerating the proofs), without
touching the theorem statements and hypotheses.
On SPEC\,/\,PolyBench, this optimization sped up \sysG by
1.35$\times$\,/\,1.22$\times$ and \sysC by 1.14$\times$\,/\,1.09$\times$.

\subsection{TCB Comparison}
\label{sec:eval:tcb}
\begin{table}[t]
\centering
\footnotesize
\setlength{\tabcolsep}{4pt}
\caption{Lines of Rocq in the trusted theorem statements.}
\label{fig:thm:breakdown}
\begin{tabular}{l r}
\toprule
Specification component                 & Lines \\
\midrule
Theorem statements                      & 390   \\
State equivalence                       & 560   \\
Semantics wrappers for Wasm and C       & 704   \\
Host and runtime assumptions            & 208   \\
Call and instantiation premises         & 587   \\
\midrule
Total                                   & 2,449 \\
\bottomrule
\end{tabular}
\end{table}

\sys was designed to have a manageable and compact TCB.
This TCB has three parts.

\begin{CompactItemize}
\item The code we wrote and trust: the theorem statements (\specloc, broken
down in \Cref{fig:thm:breakdown}), the pretty printer (\printerloc), the driver
(\driverloc), and the runtime functions (\runtimeloc), \tcbloc in total; all
axioms are from CompCert and the Rocq standard library and none are declared in
this project.
\item The mechanizations we build on: WasmCert's semantics and binary parser,
and CompCert's semantics.
\item The toolchain: the Rocq kernel, the OCaml extractor, the OCaml compiler,
runtime, and standard library, and the C compiler used on the emitted code
(CompCert for \sysC; Clang or GCC for \sysG).
\end{CompactItemize}

\sysC trusts all three parts of this TCB.
\sysG, although it does not compile with CompCert, still trusts CompCert's front
end: \sys checks the pretty printer's output by parsing it back with that front
end (\S\ref{sec:theorem:tests}).

To  demonstrate that \sys's TCB size is in-line with prior high-assurance Wasm
compilers (which guarantee isolation alone), we briefly outline the TCBs of
vWasm and rWasm~\cite{rwasm}.
vWasm's sandboxing theorem is $\sim$3.6\,KLOC, its x64 target semantics is
$\sim$2.6\,KLOC, and its pretty printer is $\sim$1.5\,KLOC ($\sim$7.7\,KLOC in
total); its TCB includes F*, Z3, and OCaml. In contrast to vWasm, which proves
only isolation, \sysC prove's functional correctness \emph{and} isolation.
The rWasm compiler is not verified, but is nonetheless a useful comparison point
with \sysG, which includes Clang/LLVM in its TCB; rWasm is
$\sim$3.8\,KLOC of Rust and trusts rustc/LLVM.

\subsection{Bug Detection}
\label{sec:eval:bug-detection}

To test whether \sys rules out mistakes that compiler writers actually make,
we inject bugs into our compiler.
Specifically, we inject bugs from the official wasm2c between 2018 and 2026.
Of the 38 bugs that can arise in the setting \sys supports (Wasm~1.0 on x86-64
Linux), 25 have no counterpart in \sys or lie in its trusted components,
so we inject the other 13 into the verified code generator or the
round-trip-checked pretty printer; 11 of these change the behavior of some
compiled program.
Since almost any change breaks some proof script, we count a bug as caught only if we prove in Rocq that the correctness or sandboxing theorem is \emph{false} for the mutated compiler,
or if translation validation of the generated C fails.
\Cref{sec:appendix:bugs} gives full details of the study.

\para{Results}
The proofs refute 7 of the 11 bugs (e.g., an address-plus-offset that wraps
around before the bounds check), and translation validation catches 1.
Each of the 3 uncaught bugs exposes a known limitation: one is masked because our
runtime contract allows \texttt{realloc} to always fail, one yields C that the C
compiler rejects rather than miscompiles, and one shows up only when instantiation
traps partway through, where our theorem does not constrain imported memory.

\section{Related Work}
\label{sec:related-work}

Our work builds on a long line of excellent work.
Many projects have set out to make Wasm, and compilers in general, trustworthy.
This includes work that formalizes Wasm's semantics and verifies its reference
interpreters, verifies the isolation of Wasm and other sandboxing tools, and
produces end-to-end verified or partially verified compilers.
We discuss these as well as recent work on AI-assisted verification for systems.

\para{Verified Wasm reference interpreters}
Wasm's formal semantics~\cite{wasm}, now written in SpecTec~\cite{spectec}, make
it amenable to verification.
WasmCert-Coq~\cite{watt2021wasmcert} is a mechanization of Wasm semantics in
Rocq that we use as our semantics for \sys (it is also used by other projects,
like Iris-Wasm~\cite{iriswasm}, which verifies individual Wasm programs, and
CertiCoq-Wasm~\cite{certicoqwasm}, which compiles Rocq programs to Wasm).
WasmCert-Coq has since been extended to Wasm~2.0 with a certified
interpreter~\cite{rao2025progressful}.
WasmCert-Isabelle~\cite{watt2018mechanising} is a similar mechanization in
Isabelle/HOL; WasmRef-Isabelle~\cite{wasmref}, a verified interpreter built on
it, serves as a fuzzing oracle for Wasmtime.
WasmPi~\cite{rao2027wasmpi} is a certified Lean~4 interpreter for Wasm~3.0.
These artifacts serve as references and test oracles; \sys, in contrast, is a
verified compiler for production use.

\para{Verified isolation of Wasm/sandboxing tools}
Many tools prove isolation of compiled Wasm modules.
vWasm~\cite{rwasm} proves in F$^\star$ that its compiler sandboxes code; rWasm
gets isolation by compiling to safe Rust.
WaVe~\cite{wave} verifies the isolation of a Wasm runtime's host interactions.
VeriWasm~\cite{veriwasm, zerocost} checks that binaries produced by a specific
Wasm code generator (Cranelift) are correctly isolated.
Outside Wasm, verified sandboxing has a long history as well.
RockSalt~\cite{rocksalt} checks that binaries from the Native Client~\cite{nacl}
sandboxing tool are correctly isolated and is itself verified in Rocq.
Kroll et al.~\cite{kroll2014portable} and Besson et
al.~\cite{besson2019compiling} instead build sandboxing into CompCert, reusing
its correctness proof to carry isolation down to assembly.
These tools prove only isolation; \sys proves full semantic preservation,
including isolation.

\para{End-to-end verified compilers}
CompCert~\cite{leroy2009backend} is a verified optimizing compiler from C to
assembly, and CakeML~\cite{tan2019verified} is one for ML.
CompCert also serves as a verified backend for other verified toolchains:
V\'elus~\cite{velus} and Jitk~\cite{jitk} compile Lustre and in-kernel BPF
respectively into CompCert's intermediate languages and compose their proofs
with CompCert's, and CertiRocq~\cite{anand2017certicoq} compiles Rocq to
CompCert's Clight.
These projects took teams of experts years to build.
\sys takes the same approach for Wasm, additionally proving that compiled
modules cannot access host memory; by reusing WasmCert-Coq's semantics and
harnessing agentic verification, we also built it in months rather than years.

\para{Partially verified production compilers}
Alive~\cite{alive} verifies LLVM's peephole optimizations, and
Vellvm~\cite{zhao2012formalizing, vellvmssa} formalizes LLVM IR and verifies an
SSA-construction pass.
Arrival~\cite{arrival} and Crocus~\cite{crocus} verify the Cranelift Wasm
code generator's instruction-lowering rules.
Jitterbug~\cite{jitterbug} verifies code generation in the Linux kernel's BPF
JITs.
VeRA~\cite{vera} verifies the range analysis in Firefox's JavaScript JIT, and
Icarus~\cite{icarus} reimplements its inline-cache generators to verify their
safety.
Translation validation~\cite{translationvalidation} checks each compiler run for
semantic preservation; certifying compilation~\cite{certifyingcompilation}
instead emits a proof~\cite{pcc} that the output satisfies a safety property.
These techniques have been implemented for
GCC~\cite{necula2000translation, sel4tv}, LLVM~\cite{valuegraphtv, alive2,
armtv, crellvm}, and V8's JavaScript JIT~\cite{turbotv}.
These efforts verify either part of a compiler or each compilation individually;
\sys, in contrast, verifies its entire Wasm-to-C compiler and composes it with
the verified CompCert C compiler for an end-to-end guarantee.

\para{AI-assisted verification}
Recent agentic development efforts have verified the safety or end-to-end
correctness of several systems.
MachCSL~\cite{kaashoek2026extending} is a framework for verifying systems and
has been used to verify the xv6 operating system.
Axon~\cite{rinard2026testing} is a compiler from a Fortran-like language to
assembly, with semantics and proofs generated agentically.
SafeJIT~\cite{safejit} proves crash safety for a JIT compiler.
Agents have also helped migrate and improve existing verified
compilers, as in a Lean port of
CompCert~\cite{wang2026compcert4leanportingverifiedc}, a version of
CompCert with new verified optimizations~\cite{utinfraai2026compcert}, and
CertiRocq, whose end-to-end proof was completed by agents and composed with
CompCert's~\cite{paraskevopoulou2026machine,certirocq-full-verif}.
Unlike these efforts, \sys is a new verified compiler whose theorem statements
we wrote by hand and locked against agent edits.

LLM-based provers such as AutoVerus~\cite{autoverus}, Baldur~\cite{baldur},
COPRA~\cite{copra}, Rango~\cite{rango}, and Lean Copilot~\cite{leancopilot}
prove individual theorems; \sys uses a general-purpose agent to prove an entire compiler correct.

\subsection*{Acknowledgments}
Thanks to Loris D'Antoni, Ranjit Jhala, Michael Coblenz, and the UCSD ProgSys group for fruitful
discussions.
This work was supported in part by NSF grants \#2120642, \#2327336, \#2327337, \#2155235,
by gifts from Mozilla and Qualcomm, and by the Berkeley Center for Digital Assets.
Sierra Rowley is supported by the NSF Graduate Research Fellowship.
We name the compiler after the main character from ``The Book of Elsewhere'' by Keanu Reeves and China Miéville, and the babirusa he tried to understand and tame.

{\frenchspacing
\bibliographystyle{plain}
\frenchspacing
\bibliography{bib,bugs-public}
}

\clearpage
\appendix
\crefalias{section}{appendix}
\crefalias{subsection}{subappendix}
\section{Detailed Definitions}
\label{sec:appendix:defs}
This section gives the definitions behind the theorems in \Cref{sec:theorem}.

\subsection{Defining the LTSs}
\label{sec:appendix:lts}

\para{WasmCert LTS}
To define $L_W$, we wrap WasmCert's semantics with a step relation and
predicates for initial and final states.
WasmCert defines Wasm semantics over
\emph{configurations}~\cite{watt2021wasmcert}:
\[
    \mathit{hs}; S; F; e^* \hookrightarrow \mathit{hs}'; S'; F'; e^{*\prime}.
\]
A configuration consists of a host state $\mathit{hs}$, store $S$, frame
$F$, and instruction list $e^*$.
The store holds allocated functions, memories, tables, and globals; the frame
holds the current function's locals and instance.
The operand stack is represented by the prefix of values in the instruction
list.
We use configurations as the states of $L_W$.

WasmCert's relation $\hookrightarrow$ does not include a trace of observable
events.
To match CompCert's definitions, we extend the relation $\hookrightarrow$ to
emit a trace that records the program's interactions with the outside world.
Since we compile and verify one module at a time, code imported from other
Wasm modules is considered external, even if it was produced by \sys.
Calls into the \sys runtime (e.g., to grow a memory) are not host calls:
Wasm models them as instructions that update the store, so their effects
are part of the program's state.
A returning host call emits a \texttt{syscall} event
$\nu = \mathit{id}(\vec{c} \mapsto c)$, carrying the function's C name
$\mathit{id}$, arguments $\vec{c}$, and result $c$.
A trapping host call emits an \texttt{annot} event
$\mathsf{annot}(\mathit{id}, \vec{c})$.
Since host code is outside our proof, we assume that it behaves like its Wasm
counterpart: whenever a C host function returns or traps with some event, the
corresponding Wasm host function can produce the same event.
We also assume that host calls never diverge.

The Wasm LTS $L_W$ has a different initial state based on whether it represents
module instantiation or a function call.
For instantiation, the initial state is the store, frame, and initialization
instructions that WasmCert's \texttt{instantiate} produces.
For function calls, the initial state is $\mathit{hs}; S; F_\epsilon;
v^*\,(\mathsf{invoke}\ a)$, where $F_\epsilon$ is an empty frame, $S$ is a
well-typed store, and $v^*$ is a sequence of values matching the parameter types of $a$.
The instruction $\mathsf{invoke}\ a$ calls the function at address $a$ with
arguments $v^*$.

We parameterize $L_W$ over a Wasm \emph{entry} $E_W$ which determines initial
states:
\[
    E_W ::= \mathsf{inst}(m, \mathit{ev}^*, S) \mid \mathsf{call}(a, v^*, S),
\]
$\mathsf{inst}(m, \mathit{ev}^*, S)$ represents instantiating module $m$ with
imports $\mathit{ev}^*$ in store $S$, and $\mathsf{call}(a, v^*, S)$ represents
calling the function at address $a$ with arguments $v^*$ in store $S$. We write
${L_W}(E_W)$ to denote the LTS for entry $E_W$.

The final states of $L_W$ are always the same: an instruction list consisting of
only values (the result) or $\mathsf{trap}$.

$L_W$ is safe for both entries in CompCert's sense: every state
reachable from an initial state is final or can take a step.
We prove this in Rocq using WasmCert's type soundness (progress,
preservation, and the soundness of instantiation).

\para{CompCert LTS}
We define $L_C$ as a variant of CompCert's \texttt{Csem} with the same step relation but different initial and final states to match the library-style execution of \sys.
Like \texttt{Csem}, $L_C$ is parametrized over the C program $p$ being executed,
which defines the functions and global variables.
Similarly to $L_W$, the initial state of $L_C$ depends on whether it represents
module instantiation or a function call.
For instantiation, the initial state is
$\mathsf{Callstate}(\texttt{instantiate},
\ell_{\mathit{inst}}{::}\vec{c},\mathsf{Kstop}, M)$: a call to the
\texttt{instantiate} function on the instance struct at location
$\ell_{\mathit{inst}}$ with arguments $\vec{c}$ in memory $M$, where
$\mathsf{Kstop}$ indicates that there are no instructions to execute when
\texttt{instantiate} returns.
For function calls, the initial state is
$\mathsf{Callstate}(f,\ell_{\mathit{inst}}{::}\vec{c}, \mathsf{Kstop}, M)$: a
call to the function $f$ in the same way.

We parameterize $L_C$ over a C entry $E_C$ that determines its initial state:
\[
    E_C ::= \mathsf{inst}(\ell_{\mathit{inst}}, \vec{c}, M) \mid \mathsf{call}(f, \ell_{\mathit{inst}}, \vec{c}, M),
\]
$\mathsf{inst}(\ell_{\mathit{inst}}, \vec{c}, M)$ represents a call to
\texttt{instantiate} and $\mathsf{call}(f, \ell_{\mathit{inst}}, \vec{c}, M)$
represents a call to $\mathit{f}$.
We write $L_C^p(E_C)$ to denote the LTS for program $p$ and entry $E_C$.

The final states for both entries are those at \texttt{Returnstate} with the empty continuation, which indicates a successful completion, or
whose next instruction is a call to \texttt{wasm\_rt\_trap}, which indicates
that the program is about to call the runtime trap handler.

\subsection{The Instance Relation}
\para{Values}
A Wasm value $v$ and a CompCert value $c$ are related, written $v \approx c$, when they have the same type and value: an i32 (i64) is a Vint (Vlong) with the same unsigned value, and since WasmCert uses CompCert's float types, an f32 (f64) is a Vsingle (Vfloat) holding the very same float.

\para{Address map}
The Wasm store keeps a list of objects for each kind (functions, tables,
memories, and globals), and code refers to an object by its index in
that list, called its \emph{address}.
The compiled C code, on the other hand, refers to these objects using pointers into C memory.
To state the relation, we introduce an \emph{address map} $\mathcal{A}$ that maps each Wasm address to the corresponding C memory location.
For memories, tables, and globals, $\mathcal{A}$ maps a Wasm address to a C memory location $\ell = (b, \delta)$, where $b$ is a block, $\delta$ an offset in that block.
For functions, $\mathcal{A}$ maps a Wasm address to a \emph{function entry:} $\langle \mathit{tag}, f, \ell_{\mathit{inst}} \rangle$, a record that identifies the signature of the C function, the function itself, and the instance it belongs to.
The address map is purely a proof construct and does not exist at runtime.
We write $\mathcal{A} \subseteq \mathcal{A}'$ when $\mathcal{A}'$ \emph{extends} $\mathcal{A}$, \ie keeps every entry of $\mathcal{A}$.
Given $\mathcal{A}$, we compare store objects by content at the locations it
gives.
For example, a Wasm memory at address $a$ is related to the C data region at
$\mathcal{A}(a)$ when their current and max sizes
agree and every byte of the region equals the corresponding Wasm byte.

\para{Funcrefs}
A table may hold functions that the module neither defines nor imports, such as
host functions the host placed there.
These have no name or compiled code to compare, so we compare funcrefs by
their entry in the address map.
Writing a C funcref as a tuple $\langle \mathit{tag}, f, \ell_{\mathit{inst}} \rangle$ for $\langle$its type tag, function pointer, and the location of the instance struct the function runs with$\rangle$, we extend $\approx$ to funcrefs, relative to $\mathcal{A}$ as:
\begin{gather*}
    \mathsf{ref.null} \approx_{\mathcal{A}} \langle 0, \mathsf{NULL}, \mathsf{NULL} \rangle \\
    \mathsf{ref}\ a \approx_{\mathcal{A}} e \quad \text{if } e \in \mathcal{A}(a)
\end{gather*}
For functions the module defines or imports, the instantiation theorem ensures
that the entry $\mathcal{A}(a)$ is the C function generated for that function;
for any other function, such as a host function, it is whatever C function the
host supplied.
Since every other relation we define is relative to the current map, we leave $\mathcal{A}$ implicit from here on and write $\approx$.

\para{Memories, tables, and globals}
Having defined the relation on values, we relate the remaining store objects by comparing their contents at the locations assigned by $\mathcal{A}$.
A Wasm memory is related to its C counterpart when their current and max sizes agree and each byte of the C data region equals the corresponding Wasm byte.
A table is related when the sizes and maxes agree and each entry is related ($\approx$) to the Wasm reference at the same index.
Finally, a global is related when it holds a related value.

\para{Module instances}
Putting these together, $\texttt{inst\_rel}(\mathcal{A}, S, \mathit{inst}_W, M, \ell_{\mathit{inst}})$
says that the instance struct at C memory location $\ell_{\mathit{inst}}$
represents the Wasm module instance $\mathit{inst}_W$ in well-typed store $S$, and
the struct's fields hold or point to what $\mathcal{A}$ gives for each object
of $\mathit{inst}_W$, and are related.
\Cref{fig:state-rel} shows an example: an instance with a memory $m$,
a table $t$, a defined global $g_0$, an imported global $g_1$, and a
defined function $a_1$.
The instance struct at $\ell_{\mathit{inst}}$ points to the locations $\mathcal{A}$ gives for each of these objects: \texttt{inst->mem} points to $\ell_m$, \texttt{inst->tables} to $\ell_t$, and \texttt{inst->g1} to $\ell_{g_1}$.
The defined global at $\ell_{g_0}$ lives inside the instance struct, while the imported one at $\ell_{g_1}$ is a pointer to the exporter's storage.
The Wasm table holds $\mathsf{ref}\ a_1$, and the C table holds the funcref $\langle \mathit{tag}_1, \texttt{wrap\_f1}, \ell_{\mathit{inst}} \rangle$ at the same index; the two are related because this is the entry $\mathcal{A}(a_1)$.

\texttt{inst\_rel} also requires \emph{separation}: distinct Wasm objects do not share C memory, so a write to one cannot change another.
This is needed because C, unlike Wasm, does not keep store objects apart.
In Wasm, store objects are disjoint by construction: a store to memory $m$ never changes global $g_1$.
In C, they are bytes at the locations $\mathcal{A}$ gives, and nothing prevents two of them from overlapping.
For instance, if an imported global $g_1$ were placed inside the data of a memory $m$, changing the value of $g_1$ would also change $m$ in C but not in Wasm.
No compiler could satisfy semantic correctness in such cases, so we require that $\mathcal{A}$ maps distinct Wasm objects to disjoint C memory.

\subsection{Semantic Correctness Theorems}
\label{sec:appendix:semthm}

\para{Backward simulation with postcondition}

\begin{definition}[Backward simulation with postcondition]
    Given LTSs $L_W$ (source) and $L_C$ (target), and a relation
    $\mathit{post}$ on their states, we write
    $L_W \succeq_{\mathit{post}} L_C$ when
    $L_W \succeq L_C$ holds with a matching relation $\sim$
    such that whenever $s_W \sim s_C$, $s_W$ is safe, and
    $\mathit{final}(s_C,n)$, there exists a state $s_W'$ such that
    $s_W \xrightarrow{\epsilon *} s_W'$,
    $\mathit{final}(s_W',n)$, and
    $\mathit{post}(s_W',s_C)$.
\end{definition}

Similarly, we extend behaviors to record final states for terminating case so the same postcondition applies when comparing two behaviors.
We write $L \Downarrow \mathsf{terminates}(t, s)$ when $L$ runs from an initial state to a final state $s$, emitting trace $t$.
Two behaviors $B_W$ and $B_C$ \emph{match under} $\mathit{post}$, written $B_W \approx_{\mathit{post}} B_C$, when they are the same kind of behavior with the same trace, and if they terminate in states $s_W$ and $s_C$, $\mathit{post}(s_W, s_C)$ holds.

\begin{definition}[Refinement with postcondition]
    \label{def:refine}
    $L_C$ \emph{refines} $L_W$ under $\mathit{post}$, written
    $L_C \sqsubseteq_{\mathit{post}} L_W$, when for every $B_C$ with
    $L_C \Downarrow B_C$, there is $B_W$ with $L_W \Downarrow B_W$ and
    $B_W \approx_{\mathit{post}} B_C$.
\end{definition}
\noindent
CompCert's result extends to postconditions:

\begin{lemma}
    \label{lem:refine}
    If $L_W \succeq_{\mathit{post}} L_C$ and $\mathit{Safe}(L_W)$, then
    $L_C \sqsubseteq_{\mathit{post}} L_W$.
\end{lemma}

\para{Preconditions}
Each theorem holds under a precondition on a context $\Gamma$ that collects the
parameters of the operation:
\begin{align*}
    \Gamma_{\mathit{inst}} & = (\mathit{mode}, m, p, S, \mathit{ev}^*, M, \ell_{\mathit{inst}}, \vec{c}, \mathcal{A})                         \\
    \Gamma_{\mathit{call}} & = (\mathit{mode}, m, p, \mathcal{A}, S, \mathit{inst}_W, M, \ell_{\mathit{inst}}, a, v^*, \vec{c})
\end{align*}
Both $\mathit{Pre}_{\mathit{inst}}(\Gamma_{\mathit{inst}})$ and
$\mathit{Pre}_{\mathit{call}}(\Gamma_{\mathit{call}})$ require that
$\mathit{compile}_{\mathit{mode}}(m) = \mathsf{OK}(p)$, that $M$ is
well-formed, and that the \sys runtime behaves as specified, \eg
\texttt{calloc} returns zeroed memory.

$\mathit{Pre}_{\mathit{inst}}$ additionally requires that Wasm instantiation of
$m$ with $\mathit{ev}^*$ in the well-typed store $S$ succeeds, and that:
\begin{itemize}
    \item \emph{Imports}: each import in $\mathit{ev}^*$ is read from $\vec{c}$ through accessor functions that return the location $\mathcal{A}$ gives; imported functions are host functions that $\mathcal{A}$ maps to the C functions in $p$.
    \item \emph{Separation}: the objects $\mathcal{A}$ maps do not overlap, the data of each memory and table is on a block of its own, and the instance struct is writable and separate from them.
    \item \emph{Allocation}: imported memory and table data were allocated with \texttt{malloc}, so the compiled code may \texttt{realloc} them.
    \item \emph{No start function}: the start function is just a function call, which the function call theorem covers.
\end{itemize}
$\mathit{Pre}_{\mathit{call}}$ additionally requires that:
\begin{itemize}
    \item \emph{Instance}: $\texttt{inst\_rel}(\mathcal{A}, S, \mathit{inst}_W, M, \ell_{\mathit{inst}})$.
    \item \emph{Callee}: $a$ is the address of a function of $\mathit{inst}_W$, and $\mathcal{A}$ maps $a$ to the C function $f$ of $p$ together with the location $\ell_a$ of the instance struct it runs with. $\ell_a$ may differ from $\ell_{\mathit{inst}}$ when $a$ is imported from another instance.
    \item \emph{Arguments}: the C arguments $\vec{c}$ represent $v^*$, at the parameter types of $a$.
    \item \emph{Host}: $p$ is linked with host code whose functions behave like their Wasm counterparts, and the host's Wasm memories can grow up to the limit.
\end{itemize}
The Rocq definitions (\texttt{inst\_assumptions} and \texttt{call\_assumptions})
also include technical conditions that we omit here.

\para{Postconditions}
Instantiation allocates the module's own memory, table, globals, and functions,
so the address map must grow to cover them.
The postcondition $\mathit{post}_{\mathit{inst}}$ holds of a final Wasm state,
with store $S'$ and module instance $\mathit{inst}_W$, and a final C state with
memory $M'$, when either both returned and
$\texttt{inst\_rel}(\mathcal{A}', S', \mathit{inst}_W, M', \ell_{\mathit{inst}})$
for some $\mathcal{A}'$ that extends $\mathcal{A}$, or both trapped (\eg because
a data segment does not fit in memory).
Because $\mathcal{A}'$ is existentially quantified, it is the \emph{proof} that
chooses the C location of each new object.

The postcondition $\mathit{post}_{\mathit{call}}$ holds of a final Wasm state
with store $S'$ and a final C state with memory $M'$ when either both returned
related results or both trapped, and in both cases
$\texttt{inst\_rel}(\mathcal{A}', S', \mathit{inst}_W, M', \ell_{\mathit{inst}})$
for some $\mathcal{A}'$ that extends $\mathcal{A}$.
The address map may grow because host functions called along the way can
allocate new objects, \eg a function that the host stores into the module's
table.
The relation holds after a trap too: Wasm keeps the effects that happened
before the trap, and so does C.

\para{Theorems}
\begin{theorem}[Instantiation Backward Simulation]
    \label{thm:inst-formal}
    If $\mathit{Pre}_{\mathit{inst}}(\Gamma_{\mathit{inst}})$, then
    \[
        L_W(\mathsf{inst}(m, \mathit{ev}^*, S))
        \succeq_{\mathit{post}_{\mathit{inst}}}
        L_C^p(\mathsf{inst}(\ell_{\mathit{inst}}, \vec{c}, M)).
    \]
\end{theorem}

\begin{theorem}[Function Call Backward Simulation]
    \label{thm:call-formal}
    If $\mathit{Pre}_{\mathit{call}}(\Gamma_{\mathit{call}})$, then
    \[
        L_W(\mathsf{call}(a, v^*, S))
        \succeq_{\mathit{post}_{\mathit{call}}}
        L_C^p(\mathsf{call}(f, \ell_a, \vec{c}, M)).
    \]
\end{theorem}

\noindent
Thus, if \texttt{instantiate} returns, the resulting C instance struct
represents the new Wasm instance under an extended address map; if it traps,
Wasm instantiation traps as well.
Similarly, the C and Wasm executions of a call make the same host calls in the
same order, and the instance relation holds when execution returns or traps.
Since the simulation is backward, it also determines the behaviors of the C
program, provided the Wasm side is safe (\S\ref{sec:appendix:lts});
by \Cref{lem:refine}:

\begin{corollary}
    \label{cor:inst-refine}
    If $\mathit{Pre}_{\mathit{inst}}(\Gamma_{\mathit{inst}})$, then
    \[
        L_C^p(\mathsf{inst}(\ell_{\mathit{inst}}, \vec{c}, M))
        \sqsubseteq_{\mathit{post}_{\mathit{inst}}}
        L_W(\mathsf{inst}(m, \mathit{ev}^*, S)).
    \]
\end{corollary}

\begin{corollary}
    \label{cor:call-refine}
    If $\mathit{Pre}_{\mathit{call}}(\Gamma_{\mathit{call}})$, then
    \[
        L_C^p(\mathsf{call}(f, \ell_a, \vec{c}, M))
        \sqsubseteq_{\mathit{post}_{\mathit{call}}}
        L_W(\mathsf{call}(a, v^*, S)).
    \]
\end{corollary}

\subsection{Isolation}
\label{sec:appendix:sandbox}

\para{Restricted memory}
We limit which memory the compiled code may access with CompCert's memory model, which gives each byte a permission; a step that reads or writes a byte without permission gets stuck.
For a C state $s$, we write $\mathit{mem}(s)$ for its memory and $s[M]$ for $s$ with its memory replaced by $M$.
For a set of locations $\Lambda$, the \emph{restriction} $M|_\Lambda$ is $M$ with permissions only at the locations in $\Lambda$.
A state $s$ \emph{stays in} $\Lambda$ when every step from $s$ can also be taken in the restricted memory:
$s \xrightarrow{t} s'$ implies $s[\mathit{mem}(s)|_\Lambda] \xrightarrow{t} s'[\mathit{mem}(s')|_\Lambda]$.
Such a step accesses only $\Lambda$, since any other access would get stuck in the restricted memory.

\para{Sandbox and owned memory}
The compiled code may access two kinds of memory.
The \emph{sandbox} is memory that the host allocated and hands to the compiled code: the C memory of the Wasm objects it works on.
\emph{Owned} memory is memory the compiled code allocates itself, such as its stack frames and, during instantiation, the module's own memory and table.
All other memory belongs to the host, and the compiled code may not access it.

The sandbox depends on the operation.
Given $\Gamma_{\mathit{inst}}$, the sandbox $\Sigma_{\mathit{inst}}(M)$ is the instance struct at $\ell_{\mathit{inst}}$, the imported memories, tables, and globals as $\mathcal{A}$ maps them before instantiation, and the global variables of $p$, which hold the data segments; it does not depend on $M$.
Given $\Gamma_{\mathit{call}}$, the sandbox $\Sigma_{\mathit{call}}(M)$ is the instance struct at $\ell_{\mathit{inst}}$ and the objects its fields point to in $M$: memory~0 and table~0 (their structs and data blocks) and the imported globals.

\para{Sandboxed semantics}
For $\Sigma \in \{\Sigma_{\mathit{inst}}, \Sigma_{\mathit{call}}\}$, the sandboxed LTS $L_C^{p,\Sigma}(E_C)$ has states $(s, R, O)$ of a C state $s$, a sandbox $R$, and the set $O$ of owned blocks.
It starts from the initial state of $L_C^p(E_C)$ with $R = \Sigma(M)$, where $M$ is the memory of $E_C$, and $O = \emptyset$, has the same final states, and steps as follows, writing $V$ and $V'$ for the blocks allocated in $\mathit{mem}(s)$ and $\mathit{mem}(s')$:
\begin{itemize}
    \item if $s$ is not a host call, $s \xrightarrow{t} s'$, and $s$ stays in $R \cup O \cup \overline{V}$, then $(s, R, O) \xrightarrow{t} (s', R, O \cup (V' \setminus V))$;
    \item if $s$ is a host call and $s \xrightarrow{t} s'$, then $(s, R, O) \xrightarrow{t} (s', \Sigma(\mathit{mem}(s')), O)$.
\end{itemize}
A step of the compiled code may thus access the sandbox, owned blocks, and blocks it allocates itself ($\overline{V}$), which then become owned ($V' \setminus V$); host functions run without restriction.

\begin{theorem}[Sandboxed instantiation]
    \label{thm:inst-sandbox}
    If $\mathit{Pre}_{\mathit{inst}}(\Gamma_{\mathit{inst}})$, then
    \[
        \begin{aligned}
             & L_W(\mathsf{inst}(m, \mathit{ev}^*, S)) \\
             & \quad \succeq_{\mathit{post}_{\mathit{inst}}}
            L_C^{p,\Sigma_{\mathit{inst}}}(\mathsf{inst}(\ell_{\mathit{inst}}, \vec{c}, M)).
        \end{aligned}
    \]
\end{theorem}

\begin{theorem}[Sandboxed function call]
    \label{thm:call-sandbox}
    If $\mathit{Pre}_{\mathit{call}}(\Gamma_{\mathit{call}})$, then
    \[
        L_W(\mathsf{call}(a, v^*, S))
        \succeq_{\mathit{post}_{\mathit{call}}}
        L_C^{p,\Sigma_{\mathit{call}}}(\mathsf{call}(f, \ell_a, \vec{c}, M)).
    \]
\end{theorem}

\noindent
Similarly, by \Cref{lem:refine}:

\begin{corollary}
    \label{cor:inst-sandbox-refine}
    If $\mathit{Pre}_{\mathit{inst}}(\Gamma_{\mathit{inst}})$, then
    \[
        \begin{aligned}
             & L_C^{p,\Sigma_{\mathit{inst}}}(\mathsf{inst}(\ell_{\mathit{inst}}, \vec{c}, M)) \\
             & \quad \sqsubseteq_{\mathit{post}_{\mathit{inst}}}
            L_W(\mathsf{inst}(m, \mathit{ev}^*, S)).
        \end{aligned}
    \]
\end{corollary}

\begin{corollary}
    \label{cor:call-sandbox-refine}
    If $\mathit{Pre}_{\mathit{call}}(\Gamma_{\mathit{call}})$, then
    \[
        L_C^{p,\Sigma_{\mathit{call}}}(\mathsf{call}(f, \ell_a, \vec{c}, M))
        \sqsubseteq_{\mathit{post}_{\mathit{call}}}
        L_W(\mathsf{call}(a, v^*, S)).
    \]
\end{corollary}

\section{Per-Benchmark Performance Results}
\label{sec:appendix:perf}

Tables~\ref{tab:polybench-ablation} and~\ref{tab:spec-ablation} report each
build's run time relative to native for every benchmark in PolyBench-C and
SPEC CPU2006; \Cref{fig:geomean} summarizes them by geometric mean.

\definecolor{blueA}{HTML}{1C5CAB}
\definecolor{blueB}{HTML}{2A78D6}
\definecolor{blueC}{HTML}{86B6EF}
\definecolor{blueD}{HTML}{B7D3F6}
\definecolor{blueE}{HTML}{DCEBFC}
\definecolor{blueHead}{HTML}{0D366B}

\begin{table}[t]
\centering
\small
\setlength{\tabcolsep}{5pt}
\caption{PolyBench-C, LARGE dataset: run time relative to native. Times come from PolyBench's own timer around the kernel. Each value is the median of 5 runs. The Native column is absolute time in seconds; Geomean is the geometric mean of each build's time relative to native. Deeper blue is closer to native.}
\label{tab:polybench-ablation}
\resizebox{\linewidth}{!}{%
\begin{tabular}{l r rrrrrr}
\toprule
\rowcolor{blueHead}\textcolor{white}{\textbf{Benchmark}} & \textcolor{white}{\textbf{Native (s)}} & \textcolor{white}{\textbf{\sys-guard}} & \textcolor{white}{\textbf{wasm2c}} & \textcolor{white}{\textbf{Wasmtime}} & \textcolor{white}{\textbf{rWasm}} & \textcolor{white}{\textbf{\sys-compcert}} & \textcolor{white}{\textbf{vWasm}} \\
\midrule
2mm & 3.43 & \cellcolor{blueB}\textcolor{white}{1.44} & \cellcolor{blueA}\textcolor{white}{1.00} & \cellcolor{blueA}\textcolor{white}{1.04} & \cellcolor{blueB}\textcolor{white}{1.17} & \cellcolor{blueE}4.18 & \cellcolor{blueE}7.56 \\
3mm & 5.68 & \cellcolor{blueB}\textcolor{white}{1.39} & \cellcolor{blueA}\textcolor{white}{0.97} & \cellcolor{blueA}\textcolor{white}{0.99} & \cellcolor{blueB}\textcolor{white}{1.18} & \cellcolor{blueD}3.96 & \cellcolor{blueE}7.17 \\
adi & 15.8 & \cellcolor{blueB}\textcolor{white}{1.11} & \cellcolor{blueA}\textcolor{white}{1.00} & \cellcolor{blueA}\textcolor{white}{0.99} & \cellcolor{blueA}\textcolor{white}{1.01} & \cellcolor{blueD}2.31 & \cellcolor{blueD}3.93 \\
atax & 9.8\,ms & \cellcolor{blueD}2.02 & \cellcolor{blueB}\textcolor{white}{1.38} & \cellcolor{blueB}\textcolor{white}{1.40} & \cellcolor{blueC}1.71 & \cellcolor{blueE}5.79 & 10.81 \\
bicg & 17.2\,ms & \cellcolor{blueB}\textcolor{white}{1.11} & \cellcolor{blueA}\textcolor{white}{1.00} & \cellcolor{blueA}\textcolor{white}{1.00} & \cellcolor{blueA}\textcolor{white}{1.01} & \cellcolor{blueD}3.43 & \cellcolor{blueE}5.90 \\
cholesky & 2.55 & \cellcolor{blueB}\textcolor{white}{1.15} & \cellcolor{blueA}\textcolor{white}{1.01} & \cellcolor{blueA}\textcolor{white}{1.01} & \cellcolor{blueA}\textcolor{white}{1.03} & \cellcolor{blueE}4.03 & \cellcolor{blueE}6.63 \\
correlation & 10.0 & \cellcolor{blueA}\textcolor{white}{0.96} & \cellcolor{blueA}\textcolor{white}{1.00} & \cellcolor{blueA}\textcolor{white}{1.00} & \cellcolor{blueA}\textcolor{white}{1.00} & \cellcolor{blueB}\textcolor{white}{1.14} & \cellcolor{blueC}1.76 \\
covariance & 10.0 & \cellcolor{blueA}\textcolor{white}{0.96} & \cellcolor{blueA}\textcolor{white}{1.00} & \cellcolor{blueA}\textcolor{white}{1.00} & \cellcolor{blueA}\textcolor{white}{1.00} & \cellcolor{blueB}\textcolor{white}{1.14} & \cellcolor{blueC}1.68 \\
deriche & 0.45 & \cellcolor{blueA}\textcolor{white}{1.07} & \cellcolor{blueA}\textcolor{white}{1.02} & \cellcolor{blueA}\textcolor{white}{1.02} & \cellcolor{blueA}\textcolor{white}{1.07} & \cellcolor{blueC}1.71 & \cellcolor{blueD}2.62 \\
doitgen & 1.00 & \cellcolor{blueB}\textcolor{white}{1.32} & \cellcolor{blueA}\textcolor{white}{1.02} & \cellcolor{blueA}\textcolor{white}{1.04} & \cellcolor{blueB}\textcolor{white}{1.21} & \cellcolor{blueE}4.17 & \cellcolor{blueE}7.82 \\
durbin & 5.0\,ms & \cellcolor{blueD}2.30 & \cellcolor{blueC}1.55 & \cellcolor{blueC}1.60 & \cellcolor{blueD}2.40 & \cellcolor{blueE}5.82 & 11.67 \\
fdtd-2d & 2.07 & \cellcolor{blueD}3.27 & \cellcolor{blueC}1.77 & \cellcolor{blueC}1.83 & \cellcolor{blueD}2.77 & 9.04 & 17.45 \\
floyd-warshall & 22.2 & \cellcolor{blueB}\textcolor{white}{1.39} & \cellcolor{blueB}\textcolor{white}{1.39} & \cellcolor{blueB}\textcolor{white}{1.31} & \cellcolor{blueD}2.38 & \cellcolor{blueE}6.11 & 16.56 \\
gemm & 0.71 & \cellcolor{blueE}4.79 & \cellcolor{blueD}2.68 & \cellcolor{blueD}2.90 & \cellcolor{blueE}4.01 & 15.88 & 26.25 \\
gemver & 38.2\,ms & \cellcolor{blueC}1.65 & \cellcolor{blueB}\textcolor{white}{1.17} & \cellcolor{blueB}\textcolor{white}{1.20} & \cellcolor{blueB}\textcolor{white}{1.34} & \cellcolor{blueD}3.49 & \cellcolor{blueE}5.60 \\
gesummv & 7.3\,ms & \cellcolor{blueA}\textcolor{white}{1.02} & \cellcolor{blueA}\textcolor{white}{1.01} & \cellcolor{blueA}\textcolor{white}{1.01} & \cellcolor{blueA}\textcolor{white}{1.09} & \cellcolor{blueD}3.22 & \cellcolor{blueE}5.70 \\
gramschmidt & 18.9 & \cellcolor{blueA}\textcolor{white}{0.96} & \cellcolor{blueA}\textcolor{white}{0.99} & \cellcolor{blueA}\textcolor{white}{1.01} & \cellcolor{blueA}\textcolor{white}{0.99} & \cellcolor{blueA}\textcolor{white}{0.99} & \cellcolor{blueB}\textcolor{white}{1.43} \\
heat-3d & 3.38 & \cellcolor{blueE}5.27 & \cellcolor{blueD}2.53 & \cellcolor{blueD}2.69 & \cellcolor{blueD}3.32 & 12.34 & 22.20 \\
jacobi-1d & 1.3\,ms & \cellcolor{blueE}5.64 & \cellcolor{blueD}2.57 & \cellcolor{blueD}2.69 & \cellcolor{blueE}4.07 & 13.26 & 26.19 \\
jacobi-2d & 2.20 & \cellcolor{blueE}4.40 & \cellcolor{blueD}2.36 & \cellcolor{blueD}2.43 & \cellcolor{blueE}4.26 & 9.60 & 22.21 \\
lu & 8.40 & \cellcolor{blueB}\textcolor{white}{1.19} & \cellcolor{blueA}\textcolor{white}{1.04} & \cellcolor{blueA}\textcolor{white}{1.01} & \cellcolor{blueA}\textcolor{white}{1.03} & \cellcolor{blueD}2.76 & \cellcolor{blueE}4.82 \\
ludcmp & 7.94 & \cellcolor{blueB}\textcolor{white}{1.16} & \cellcolor{blueA}\textcolor{white}{1.04} & \cellcolor{blueB}\textcolor{white}{1.10} & \cellcolor{blueA}\textcolor{white}{1.04} & \cellcolor{blueD}2.44 & \cellcolor{blueE}4.37 \\
mvt & 34.3\,ms & \cellcolor{blueB}\textcolor{white}{1.18} & \cellcolor{blueA}\textcolor{white}{1.03} & \cellcolor{blueA}\textcolor{white}{1.06} & \cellcolor{blueB}\textcolor{white}{1.11} & \cellcolor{blueC}1.96 & \cellcolor{blueD}3.62 \\
nussinov & 8.52 & \cellcolor{blueA}\textcolor{white}{1.03} & \cellcolor{blueA}\textcolor{white}{1.00} & \cellcolor{blueA}\textcolor{white}{1.05} & \cellcolor{blueA}\textcolor{white}{1.08} & \cellcolor{blueC}1.76 & \cellcolor{blueE}6.44 \\
seidel-2d & 36.1 & \cellcolor{blueA}\textcolor{white}{1.02} & \cellcolor{blueA}\textcolor{white}{1.03} & \cellcolor{blueA}\textcolor{white}{1.05} & \cellcolor{blueA}\textcolor{white}{1.05} & \cellcolor{blueB}\textcolor{white}{1.22} & \cellcolor{blueD}2.33 \\
symm & 4.28 & \cellcolor{blueB}\textcolor{white}{1.14} & \cellcolor{blueA}\textcolor{white}{1.02} & \cellcolor{blueA}\textcolor{white}{1.04} & \cellcolor{blueA}\textcolor{white}{1.06} & \cellcolor{blueD}2.31 & \cellcolor{blueE}4.07 \\
syr2k & 6.35 & \cellcolor{blueB}\textcolor{white}{1.18} & \cellcolor{blueA}\textcolor{white}{1.05} & \cellcolor{blueA}\textcolor{white}{1.02} & \cellcolor{blueA}\textcolor{white}{1.05} & \cellcolor{blueD}2.37 & \cellcolor{blueD}3.72 \\
syrk & 1.33 & \cellcolor{blueC}1.96 & \cellcolor{blueB}\textcolor{white}{1.17} & \cellcolor{blueB}\textcolor{white}{1.34} & \cellcolor{blueB}\textcolor{white}{1.41} & \cellcolor{blueE}5.03 & 8.65 \\
trisolv & 4.0\,ms & \cellcolor{blueB}\textcolor{white}{1.20} & \cellcolor{blueA}\textcolor{white}{1.05} & \cellcolor{blueA}\textcolor{white}{1.06} & \cellcolor{blueB}\textcolor{white}{1.28} & \cellcolor{blueD}3.27 & \cellcolor{blueE}6.30 \\
trmm & 4.20 & \cellcolor{blueA}\textcolor{white}{1.01} & \cellcolor{blueA}\textcolor{white}{1.01} & \cellcolor{blueA}\textcolor{white}{1.01} & \cellcolor{blueA}\textcolor{white}{1.01} & \cellcolor{blueC}1.64 & \cellcolor{blueD}2.59 \\
\midrule
\textbf{Geomean} &  & \cellcolor{blueC}1.54 & \cellcolor{blueB}\textcolor{white}{1.22} & \cellcolor{blueB}\textcolor{white}{1.25} & \cellcolor{blueB}\textcolor{white}{1.43} & \cellcolor{blueD}3.42 & \cellcolor{blueE}6.23 \\
\bottomrule
\end{tabular}}
\end{table}

\begin{table}[t]
\centering
\small
\setlength{\tabcolsep}{5pt}
\caption{SPEC2006, the Wasm-compatible SPECint benchmarks at ref size: run time relative to native. Times are the wall time summed over a benchmark's ref inputs, which includes process startup and, for Wasmtime, loading the compiled module. Each value is the median of 3 runs. The Native column is absolute time in seconds; Geomean is the geometric mean of each build's time relative to native. Deeper blue is closer to native. vWasm cannot compile gobmk and xalancbmk; its geomean covers the remaining 7 benchmarks, and the last row gives every build's geomean over that same subset.}
\label{tab:spec-ablation}
\resizebox{\linewidth}{!}{%
\begin{tabular}{l r rrrrrr}
\toprule
\rowcolor{blueHead}\textcolor{white}{\textbf{Benchmark}} & \textcolor{white}{\textbf{Native (s)}} & \textcolor{white}{\textbf{\sys-guard}} & \textcolor{white}{\textbf{wasm2c}} & \textcolor{white}{\textbf{Wasmtime}} & \textcolor{white}{\textbf{rWasm}} & \textcolor{white}{\textbf{\sys-compcert}} & \textcolor{white}{\textbf{vWasm}} \\
\midrule
astar & 490.9 & \cellcolor{blueB}\textcolor{white}{1.12} & \cellcolor{blueA}\textcolor{white}{1.07} & \cellcolor{blueB}\textcolor{white}{1.32} & \cellcolor{blueC}1.62 & \cellcolor{blueD}2.35 & \cellcolor{blueE}4.49 \\
bzip2 & 614.9 & \cellcolor{blueB}\textcolor{white}{1.12} & \cellcolor{blueB}\textcolor{white}{1.22} & \cellcolor{blueB}\textcolor{white}{1.31} & \cellcolor{blueC}1.54 & \cellcolor{blueD}2.71 & \cellcolor{blueE}7.54 \\
gobmk & 586.3 & \cellcolor{blueA}\textcolor{white}{1.07} & \cellcolor{blueA}\textcolor{white}{1.04} & \cellcolor{blueB}\textcolor{white}{1.31} & \cellcolor{blueB}\textcolor{white}{1.34} & \cellcolor{blueD}2.36 & -- \\
h264ref & 574.2 & \cellcolor{blueC}1.61 & \cellcolor{blueB}\textcolor{white}{1.48} & \cellcolor{blueD}2.01 & \cellcolor{blueE}4.24 & \cellcolor{blueE}4.69 & 11.85 \\
hmmer & 427.5 & \cellcolor{blueB}\textcolor{white}{1.40} & \cellcolor{blueB}\textcolor{white}{1.33} & \cellcolor{blueB}\textcolor{white}{1.46} & \cellcolor{blueD}2.24 & \cellcolor{blueE}5.85 & 16.10 \\
libquantum & 293.0 & \cellcolor{blueA}\textcolor{white}{1.00} & \cellcolor{blueA}\textcolor{white}{0.98} & \cellcolor{blueC}1.62 & \cellcolor{blueB}\textcolor{white}{1.32} & \cellcolor{blueC}1.66 & \cellcolor{blueE}6.67 \\
mcf & 306.9 & \cellcolor{blueA}\textcolor{white}{0.82} & \cellcolor{blueA}\textcolor{white}{0.82} & \cellcolor{blueA}\textcolor{white}{0.90} & \cellcolor{blueA}\textcolor{white}{1.00} & \cellcolor{blueB}\textcolor{white}{1.46} & \cellcolor{blueD}2.74 \\
sjeng & 588.7 & \cellcolor{blueB}\textcolor{white}{1.23} & \cellcolor{blueB}\textcolor{white}{1.18} & \cellcolor{blueB}\textcolor{white}{1.42} & \cellcolor{blueC}1.80 & \cellcolor{blueD}2.84 & \cellcolor{blueE}7.35 \\
xalancbmk & 235.5 & \cellcolor{blueB}\textcolor{white}{1.45} & \cellcolor{blueB}\textcolor{white}{1.20} & \cellcolor{blueD}2.14 & \cellcolor{blueD}2.90 & \cellcolor{blueD}3.22 & -- \\
\midrule
\textbf{Geomean} &  & \cellcolor{blueB}\textcolor{white}{1.18} & \cellcolor{blueB}\textcolor{white}{1.13} & \cellcolor{blueB}\textcolor{white}{1.46} & \cellcolor{blueC}1.82 & \cellcolor{blueD}2.75 & \cellcolor{blueE}7.05 \\
\textbf{Geomean (7 common)} &  & \cellcolor{blueB}\textcolor{white}{1.16} & \cellcolor{blueB}\textcolor{white}{1.14} & \cellcolor{blueB}\textcolor{white}{1.40} & \cellcolor{blueC}1.78 & \cellcolor{blueD}2.75 & \cellcolor{blueE}7.05 \\
\bottomrule
\end{tabular}}
\end{table}

\section{Bug Detection Results}
\label{sec:appendix:bugs}

This section details the bug-injection study from \cref{sec:eval:bug-detection}.

\para{Bug selection}
We analyzed all 410 WABT commits that touch \texttt{wasm2c}, from its first commit (2018-01-08) to 2026-10-31.
Of these, 98 fix a bug.
We keep only those that can arise in the environment \sys supports: Wasm 1.0 on x86-64 Linux.
One commit (\texttt{38a76ebf}) fixes two bugs, and one bug (B2) is fixed by two commits.

\para{Classifying bugs}
For each bug, we locate the \sys code that does the same job as the buggy WABT code.
Nine bugs have no counterpart in \sys: they lie in the text-format parser, in signal handling, or in other parts of WABT that \sys does not have.
Sixteen lie in \sys's trusted components: the runtime, the driver, the binary parser, and the test harness.
We inject the remaining 13 into the verified code generator or the round-trip-checked pretty printer, by changing \sys to make the same mistake as the buggy WABT code.

\para{Outcomes}
An injected bug is \emph{harmless} if it does not change the behavior of any compiled program.
Otherwise, it is \emph{refuted} if we prove in Rocq that the correctness or sandboxing theorem is false for the mutated compiler, \emph{caught by the roundtrip check} if translation validation (\S\ref{sec:theorem:tests}) of the generated C fails, and \emph{not caught} otherwise.

\begin{figure}[t]
\centering
\includegraphics[width=\linewidth]{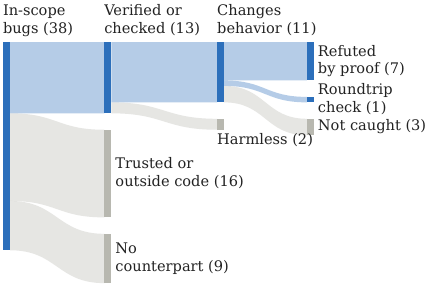}
\caption{Outcome of the 38 in-scope WABT \texttt{wasm2c} bugs. From left to right, bugs split by where their counterpart lies in \sys, whether they change behavior, and whether they are caught. Blue marks the path to a caught bug. Numbers count bugs.}
\label{fig:bug-sankey}
\end{figure}

\Cref{fig:bug-sankey} shows how the 38 bugs split at each step, and \Cref{tab:all-bugs} lists every bug with its fixing commit and outcome.

\begin{table*}[p]
\centering
\small
\caption{The 38 in-scope WABT \texttt{wasm2c} bugs, grouped as in \cref{fig:bug-sankey}. Commit is the WABT commit that fixes the bug, and Date its date. For injected bugs, the last column gives the outcome; for the others, the component that holds the counterpart.}\label{tab:all-bugs}
\begin{tabular}{@{}l l l p{0.5\linewidth} l@{}}
\toprule
& Commit & Date & Mistake & Outcome \\
\midrule
\multicolumn{5}{@{}l}{\emph{Injected: verified translator or checked printer (B1--B13, by fix date)}} \\
B1 & \texttt{e5b3830f} & 2018-06-25 & memory.grow passes realloc a page count instead of a byte count & not caught \\
B2 & \texttt{3e938b7a, cf261f2b} & 2019-08-29 & memory.grow tests the old data pointer instead of realloc's result & refuted \\
B3 & \texttt{5c48f3bd} & 2020-04-29 & address + offset wraps around before the bounds check & refuted \\
B4 & \texttt{14b17a66} & 2020-05-15 & Wasm names can collide with C library names & not caught \\
B5 & \texttt{5390bb0c} & 2020-07-29 & float-to-int trap range is off at the bounds & refuted \\
B6 & \texttt{669d0930} & 2020-12-14 & i64.load16\_u uses the i32.load16\_u helper & harmless \\
B7 & \texttt{407c5f65} & 2022-02-17 & active data segments are not bounds-checked & refuted \\
B8 & \texttt{a7d484ef} & 2022-07-11 & f32.demote/f64.promote do not quiet NaNs & refuted \\
B9 & \texttt{46e7bc54} & 2022-11-30 & C names of different kinds of entities collide & roundtrip check \\
B10 & \texttt{38a76ebf} & 2023-01-28 & memcpy(p, NULL, 0) for an empty data segment & refuted \\
B11 & \texttt{4fde5517} & 2023-02-07 & a label gets the C name of a local & harmless \\
B12 & \texttt{1d0a6334} & 2023-03-13 & data segments are written before element segments & not caught \\
B13 & \texttt{0a2a59fa} & 2024-09-23 & a funcref holds the function instead of its wrapper & refuted \\
\midrule
\multicolumn{5}{@{}l}{\emph{Trusted or outside code (not injected)}} \\
 & \texttt{8b192e6a} & 2018-03-28 & huge local count allocated eagerly & binary parser \\
 & \texttt{61372aad} & 2018-11-05 & segment index read as a byte instead of LEB128 & binary parser \\
 & \texttt{926304ec} & 2024-05-20 & crash on a file name without an extension & driver \\
 & \texttt{68a7ed27} & 2026-08-17 & abort on conflicting imports & driver \\
 & \texttt{0086e240} & 2026-10-21 & output-file write errors ignored & driver \\
 & \texttt{800a4533} & 2019-02-10 & string.h not included & runtime \\
 & \texttt{38a76ebf} & 2023-01-28 & signed shift 1\textless\textless{}31 in a NaN helper & runtime \\
 & \texttt{c886b0a7} & 2026-08-21 & forced guard-page read expands to nothing without \_\_GNUC\_\_ & runtime \\
 & \texttt{e197d0b7} & 2026-09-16 & table calloc result not checked & runtime \\
 & \texttt{a5919e92} & 2019-04-03 & assert\_uninstantiable commands skipped & test harness \\
 & \texttt{d1bb5f81} & 2019-06-07 & non-ASCII export names mis-decoded & test harness \\
 & \texttt{ea8ce4f6} & 2020-01-08 & harness breaks under Python 3 & test harness \\
 & \texttt{0292500a} & 2021-10-14 & parallel runs race on one build path & test harness \\
 & \texttt{320bf7d8} & 2022-04-20 & module \#0 never freed & test harness \\
 & \texttt{4e3f0a76} & 2023-01-18 & exit code 0 counted as all tests passed & test harness \\
 & \texttt{c2ce34ef} & 2023-11-20 & f64 constants written as long double & test harness \\
\midrule
\multicolumn{5}{@{}l}{\emph{No counterpart in \sys}} \\
 & \texttt{b94c2056} & 2018-12-04 & duplicate param and local names accepted by the text parser & --- \\
 & \texttt{0b039bf7} & 2019-07-16 & hex-float literals rounded wrongly by the text parser & --- \\
 & \texttt{6c0e0008} & 2019-07-19 & typo in the reserved-name list & --- \\
 & \texttt{d087e702} & 2020-05-13 & 64-bit table limits accepted by the text parser & --- \\
 & \texttt{44370ebc} & 2022-11-07 & signal handler kept after its alternate stack is freed & --- \\
 & \texttt{ac20a437} & 2022-11-07 & function-type registry leaked & --- \\
 & \texttt{adc9ecc3} & 2023-02-25 & raw names pasted into C comments & --- \\
 & \texttt{e790d102} & 2023-04-21 & signal-handler flag not reset on free & --- \\
 & \texttt{b287470b} & 2024-09-20 & alternate-stack pointer not reset & --- \\
\bottomrule
\end{tabular}
\end{table*}

\end{document}